\documentclass[letterpaper,11pt]{article}
\usepackage[T1]{fontenc}
\usepackage[margin=1in]{geometry}
\usepackage{setspace}
\usepackage{achemso}
\usepackage[version=4]{mhchem}
\usepackage{amsmath,amssymb}
\usepackage{booktabs,multirow,longtable}
\usepackage{graphicx}
\usepackage{xcolor}
\usepackage{microtype}
\ifdefined\iflatexml
  \newenvironment{adjustbox}[1]{}{}
  \newcommand{\clusterformula}[2]{#2}
\else
  \usepackage{adjustbox}
  \newcommand{\clusterformula}[2]{\ce{#1}}
\fi
\usepackage[section]{placeins}
\usepackage[font=small,labelfont=bf]{caption}
\usepackage{xurl}
\usepackage{hyperref}
\hypersetup{hidelinks}
\usepackage[nameinlink,noabbrev]{cleveref}
\setkeys{acs}{articletitle=true,maxauthors=15,etalmode=truncate}
\graphicspath{{figures/}}
\newcommand{\mha}{\mathrm{m}E_h}
\newcommand{\Eh}{E_h}
\newcommand{\qraw}{\textsc{Q-Raw}}
\newcommand{\cen}{\textsc{C-EN}}

\hypersetup{
  pdftitle={Sampling and Product-Space Limits in Quantum Diagonalization of Lead–Iodide Clusters},
  pdfauthor={Rinka Miura, Takashi Tsuchiya, Hideyuki Kishida, Tsubasa Itoga, Masahiko Kiminami}
}
\newcommand{\affmark}[1]{\raisebox{.55ex}{\scriptsize #1}}
\newcommand{\authorblock}{%
  \parbox{\dimexpr\textwidth-2\tabcolsep\relax}{\centering
    \large
    Rinka Miura\affmark{1,*}, Takashi Tsuchiya, Hideyuki Kishida,\\[2pt]
    Tsubasa Itoga\affmark{2} and Masahiko Kiminami\par
    \vspace{9pt}\small
    \affmark{1}Department of Applied Chemistry, Kobe City College of Technology, Kobe, Hyogo 651-2194, Japan\par
    \vspace{3pt}
    \affmark{2}Department of Applied Chemistry, Graduate School of Engineering, Chiba Institute of Technology, Narashino, Chiba 275-0016, Japan\par
    \vspace{5pt}
    \affmark{*}Email: \href{mailto:acdccit5@gmail.com}{acdccit5@gmail.com}
  }%
}
\author{\authorblock}\date{}
\title{Sampling and Product-Space Limits in Quantum Diagonalization of Lead--Iodide Clusters}
\begin{document}
\maketitle
\onehalfspacing
\begin{abstract}
In sample-based quantum diagonalization (SQD), how much of the final accuracy depends on which configurations a quantum processor samples? We tested active-sampling SQD in three lead--iodide perovskite clusters by varying the initial configurations at fixed Epstein--Nesbet selection and determinant count, using archived 16--32-qubit measurements as configuration labels and orbital-mapped ideal samples in a separate test. At 256 determinants, measured frequencies gave a lower mean energy error than diagonal-energy ranking for the tetramer and a higher one for the trimer, but the differences vanished at 4096 determinants, where the tetramer recovered 96.93\% of its active-space correlation energy. A bound derived from the full configuration interaction wave function shows that, in all 18 comparisons below the full active-space dimension, perturbative and heat-bath selection of individual determinants achieved higher fidelity than any equally sized square product of spin strings in the same orbitals.
\end{abstract}

\section{Introduction}

Computational studies of lead-halide perovskites span several levels of electronic-structure and atomistic modeling.  Periodic structures and band dispersions are commonly treated with semilocal or screened-hybrid Kohn--Sham density functional theory (DFT), while scalar-relativistic pseudopotentials and explicit spin--orbit coupling (SOC) are important for Pb- and I-containing systems.
Quasiparticle gaps and optical excitations have been refined with $GW$ and Bethe--Salpeter-equation (BSE) calculations.
\cite{Even2013SOC,Brivio2014Perovskite,Filip2014GW,Umari2014GW,Leppert2019BandGaps,Das2022BandGap,Sabino2024SOC,Leveillee2018BSE}
Thermal motion, precursor association, dissolution, and phase transitions have also been examined with ab initio molecular dynamics, classical molecular dynamics, fitted interatomic potentials, and machine-learning potentials.
\cite{Carignano2015AIMD,GutierrezSevillano2015PrecursorMD,Hata2017ForceField,Fransson2023MLP}
These approaches address complementary observables and length scales rather than a single interchangeable electronic-structure problem.

Lead--iodide precursor chemistry involves Pb--I coordination, solvent-dependent iodoplumbate speciation, structural heterogeneity, and relativistic effects.
\cite{Stevenson2017Mayer,Hamill2018Solvent,Kim2020Precursor,Hiralal2026Solvation}
Methylammonium-terminated iodoplumbate clusters provide a finite molecular representation of connected \clusterformula{PbI6}{\ensuremath{\mathrm{PbI_{6}}}} coordination units. Their frontier orbitals can respond to the local electrostatic environment and organic-cation arrangement, making the choice of correlated orbitals chemically consequential.\cite{Giorgi2016Clusters} The PB2--PB4 models examined here contain two to four six-coordinate Pb centers and charge-compensating methylammonium ions. Their active spaces retain iodide-dominated occupied orbitals and Pb-rich virtual orbitals under the same selection rule, while their complete fixed-spin determinant spaces grow from 784 to 3,312,400 configurations. This setting tests whether a compact acquired space can recover correlation in the inorganic electronic manifold as its configurational dimension grows. Different cluster boundaries and connectivities are retained explicitly, so the comparison is not a controlled size extrapolation to the bulk. The computed observables are fixed-geometry molecular energies and neutral active-space root separations.

Quantum-computing studies of perovskite-related systems remain comparatively limited.  A variational quantum eigensolver has been applied to multiband tight-binding models of metal-halide-perovskite supercells, and SQD has been demonstrated for periodic oxide Hamiltonians in calculations of material band gaps.
\cite{Lee2025PerovskiteVQE,Duriez2026PeriodicSQD}
These studies address model and periodic materials Hamiltonians.  Molecular lead--iodide precursors provide a complementary setting in which chemically related clusters can be used to test determinant selection and the contribution of finite-shot quantum sampling.

Quantum-selected configuration interaction (QSCI) and SQD construct compact correlated spaces by preparing an approximate many-electron state, measuring computational-basis configurations, and diagonalizing the Hamiltonian in a subspace derived from those measurements.
\cite{Kanno2026QSCI,RobledoMoreno2025SQD}
SQD has been applied to spin-state energetics, molecular embedding, photochemical pathways, implicit solvation, excited states, auxiliary-field quantum Monte Carlo, and periodic materials.
\cite{Liepuoniute2025Methylene,Shajan2025DMETSQD,Shivpuje2026Photochemistry,Kaliakin2025SolventSQD,Barison2025ExcitedSQD,Danilov2025AFQMCSQD,Duriez2026PeriodicSQD}
With finite measurements, however, an energetically relevant determinant may be absent simply because it was not observed.  Repeating the same measurement or enlarging the selected space without ranking missing configurations can consume quantum shots and classical diagonalization capacity without directly targeting the omitted correlation.
\cite{Reinholdt2025Limitations,VanRossum2026Sampling}

We distinguish the limits of finite sampling from those of a product space, which pairs every retained spin-up string with every retained spin-down string. At a fixed determinant count, this pairing rule can limit wave function fidelity even when the strings are chosen optimally.

Current research on QSCI and SQD spans state preparation, sampling, and the construction of compact determinant spaces.
\cite{Nakagawa2024ADAPTQSCI,Mikkelsen2025TEQSCI,Nogaki2026SymmetrySQD,VaqueroSabater2026Recovery,Stockinger2026SQDAA,Kamoshita2026CMP,VanRossum2026Sampling,Kemmoku2026GenerativeQSCI,Khandelwal2026PS,Born2026Sampling}
Here we ask which Hamiltonian-connected determinants to add when the number of available configurations is limited.  Classical selected configuration interaction (SCI) provides perturbative, heat-bath, amplitude-based, target-error, and learned ranking strategies that can inform such a procedure.
\cite{Huron1973CIPSI,Tubman2016ASCI,Holmes2016HCI,Schriber2016ACI,Zhang2020iCIPT2,Tubman2020ModernASCI,Nie2026RankSCI,Zeni2026ClassifierSQD}
Very recently, Jones et al.\ found that LUCJ-based SQD energies are less sensitive to circuit initialization than to the subsequent configuration-recovery procedure.\cite{Jones2026LUCJInitialization}
The present work complements that analysis by replacing the determinant source while holding the downstream subspace-construction procedure fixed, thereby separating source-dependent effects from subsequent classical processing.

An initial formulation of active-sampling SQD (AS-SQD) and its evaluation on spin-chain models, including an IBM hardware test, were reported in a short conference paper.\cite{Miura2026ASSQD}
The present Article extends AS-SQD to spin-factorized molecular determinant spaces and applies it to three lead--iodide precursor Hamiltonians using ten independent hardware runs per system.
Fixed-downstream source replacement, measured-count ablations, paired statistical inference, neutral-root diagnostics, and stage-resolved classical costs further distinguish the present molecular study from the earlier spin-model demonstration.

In the present implementation, AS-SQD solves the current projected problem, generates Hamiltonian-connected candidates, ranks them with an explicit acquisition function, and updates the selected space under a prescribed budget; a ground-state Epstein--Nesbet (EN) score supplies the acquisition rule.  Quantum-derived and classical initial sets are exchanged while candidate generation, scoring, updating, stopping, and final selected-CI dimension remain fixed.  Complementary standard-SQD calculations alter measured support, frequency assignment, or spin pairing before otherwise identical recovery.  Across ten independent 10,000-shot hardware runs per system, EN acquisition repairs the PB4 space to $0.300\,\mha$ error with 4096 determinants, whereas the attribution controls show that the hardware input is informative relative to uniform sampling but not persistently more accurate than the tested Hamiltonian-informed classical constructions.

A second question arises when a selected space contains every pairing of the retained $\alpha$ and $\beta$ strings. A single important pair can then require many additional, weakly coupled configurations. Related work on deterministic fields for SQD also uses perturbative information to select spin strings.\cite{Agarwal2026DF} Here we ask how much accuracy even an optimal choice of strings could recover at fixed dimension. We derive a bound on the overlap with the complete active-space state and test it against calculations that select individual determinants.
\begin{figure}[htbp]
  \centering
  \includegraphics[width=0.98\textwidth]{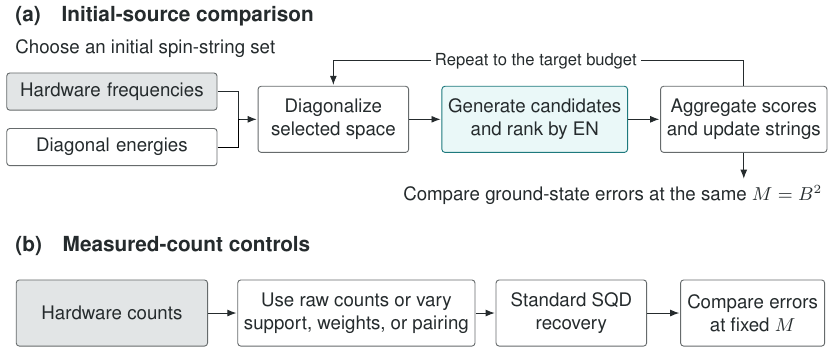}
  \caption{Active determinant acquisition for repairing a finite-shot SQD subspace.  AS-SQD enlarges an initial set obtained from quantum measurements or a classical construction through an iterative loop with replaceable candidate-generation, acquisition, aggregation, and update rules.  The present implementation uses a ground-state EN score.  Changing only the initial source while holding the complete loop and final $M=B^2$ selected-CI dimension fixed enables source attribution; transformations of measured counts are evaluated separately under identical standard-SQD recovery.}
  \label{fig:workflow}
\end{figure}

\section{Methods}

\subsection{Active determinant acquisition and attribution design}

Let $x$ be any finite source of determinants and optional weights.  It may be a hardware count dictionary, a classically generated distribution, or a determinant list from a previous calculation.  An initializer $\mathcal I$ converts $x$ into the first variational set, $\mathcal D^{(0)}=\mathcal I(x;B_0)$, where $B_0$ is the initial budget.  At iteration $k$, AS-SQD diagonalizes the Hamiltonian projected into $\mathcal D^{(k)}$ and obtains a Ritz pair $(E^{(k)},\mathbf c^{(k)})$.  The next space is constructed through
\begin{align}
  \mathcal C^{(k)} &=
  \mathcal G\!\left(H,\mathcal D^{(k)},\mathbf c^{(k)},\mathcal H^{(k)}\right),\\
  r_A^{(k)} &=
  a_{\theta}\!\left(A\mid H,\mathcal D^{(k)},E^{(k)},\mathbf c^{(k)},x,\mathcal H^{(k)}\right),\\
  \mathcal D^{(k+1)}
  &=\mathcal U_{B_{k+1}}\!\left(
  \mathcal D^{(k)},
  \mathcal P\!\left[
  \operatorname{Top}_{K_k}
  \{(A,r_A^{(k)})\}_{A\in\mathcal C^{(k)}}
  \right]
  \right).
  \label{eq:modular-framework}
\end{align}
Here $\mathcal G$ generates an external candidate pool, $a_\theta$ assigns a numerical priority to each candidate, $\mathcal P$ maps determinant-level priorities to the representation used by the solver, and $\mathcal U$ adds or replaces basis elements subject to the next budget $B_{k+1}$.  The history $\mathcal H^{(k)}$ may include previous energies, selected candidates, measurement counts, or model uncertainty.  A stopping rule terminates the loop at a requested dimension, an energy-change tolerance, an estimated missing-correlation threshold, or another declared condition.

This factorization specifies the algorithmic degrees of freedom.  A new AS-SQD variant can change $\mathcal G$ without changing the score, change $a_\theta$ without changing the candidate pool, combine several scores before $\mathcal U$, or learn $a_\theta$ from the observed energy decreases.  The output remains variational whenever the reported energy is the lowest eigenvalue of $H$ projected into the selected determinant space.  The framework does not imply that every acquisition rule is efficient or unbiased; it makes the rule and its cost explicit so that alternatives can be implemented and compared under the same outer loop.

The modular decomposition provides a direct experiment for testing the role of the initial source.  We change $x$ while keeping $\mathcal G$, $a_\theta$, $\mathcal P$, $\mathcal U$, all stopping points, and the final selected-space dimension fixed.  Let $\mathcal A$ denote that fully specified downstream calculation and let $B$ be the final spin-string budget.  The resulting ground-state error is
\begin{equation}
  Y(x;\mathcal{A},B)=
  \left|E_0\!\left[\mathcal{A}_B(x)\right]-E_0^{\mathrm{ref}}\right|.
  \label{eq:attribution-outcome}
\end{equation}
For a quantum input $q_r$ and comparator $c_r$ associated with hardware run $r$, we report the paired change caused by replacing only the input source,
\begin{equation}
  \Delta_{q-c}^{\mathcal{A}}(B)=
  \frac{1}{R}\sum_{r=1}^{R}
  \left[Y(q_r;\mathcal{A},B)-Y(c_r;\mathcal{A},B)\right].
  \label{eq:attribution-effect}
\end{equation}
Negative values favor the quantum input.  The superscript records the downstream procedure because the energy change can be assigned to the input source only when candidate generation, ranking, updating, stopping, and output dimension are unchanged.  Comparisons between different $\mathcal A$ values may still be useful engineering benchmarks, but equal final determinant dimension alone does not make them source-attribution experiments.

We evaluate two source contrasts separately: the measured distribution against uniform sampling in the correct particle-number sector, and the measured distribution against the tested problem-informed classical construction after the same acquisition procedure.  Success in the first comparison shows that the hardware distribution contains useful structure, but it does not answer the second.  Additional transformations---equalizing weights on the observed support, shuffling measured frequencies, or re-pairing measured spin halves---identify which concrete features of the count distribution affect the final energy.

The complete budget curve is part of the comparison.  A quantum-derived initializer may help at the first few budgets and still become replaceable after the common acquisition loop has added more determinants.  We therefore state directly whether the quantum-favored direction is sustained through the largest budgets that still discriminate the methods.  No asymptotic speedup or universal classical impossibility is inferred from three finite systems.

\subsection{Hamiltonians, quantum samples, and selected spaces}

We studied three neutral methylammonium iodoplumbate clusters, (MA)$_7$Pb$_2$I$_{11}$ (PB2), (MA)$_{10}$Pb$_3$I$_{16}$ (PB3), and (MA)$_{12}$Pb$_4$I$_{20}$ (PB4), where MA denotes methylammonium, \clusterformula{CH3NH3+}{\ensuremath{\mathrm{CH_{3}NH_{3}^{+}}}}. All calculations used the def2-SVP basis, with the corresponding effective core potentials for Pb and I.\cite{Weigend2005Def2,Andrae1990ECP} We used PySCF for the restricted Hartree--Fock calculations and to construct the active-space Hamiltonians.\cite{Sun2018PySCF}

\begin{figure}[htbp]
\centering
\includegraphics[width=\textwidth]{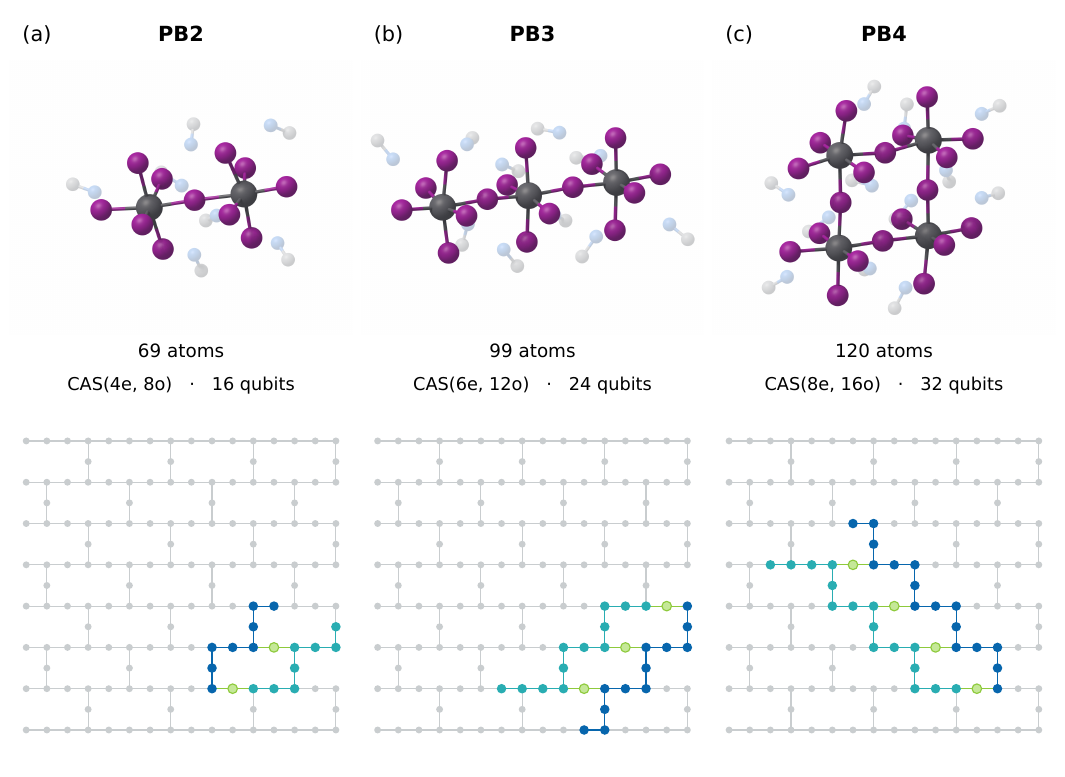}
\caption{Methylammonium iodoplumbate clusters (top) and physical-qubit layouts (bottom) for (a) PB2, (b) PB3, and (c) PB4. Pb (dark gray) and I (purple) are shown at a common scale. Pale gray C and light blue N mark the surrounding methylammonium ions. Atom counts include the omitted H atoms. CAS labels give the active electrons and spatial orbitals, and qubit counts refer to the measured register. Iodides within 3.5~\AA\ of two Pb centers form one bridge in the dimer, two in the chain, and four in the ring. The gray network shows the connectivity of the 156-qubit \texttt{ibm\_pittsburgh} device. Cyan and blue mark the measured qubits in the first and second halves of the output register, respectively. Pale green marks qubits used by gates but left unmeasured. Cyan and blue edges indicate CZ gates within each register half, and green edges show the remaining CZ connections. Figure~\ref{fig:si-structures} gives the complete structures, and Figure~\ref{fig:si-hardware-layout} identifies the physical qubits.}
\label{fig:structure-hardware}
\end{figure}

The main comparisons use fixed cluster geometries. Each Pb center has six iodide neighbors within 3.5~\AA. PB2 contains two PbI$_6$ units joined by one bridging iodide, PB3 forms a three-Pb chain with two bridges, and PB4 forms a four-Pb ring with four bridges (Figure~\ref{fig:structure-hardware}). The Supporting Information gives the complete structures, Cartesian coordinates, and Pb--I and Pb--Pb distances.
The frameworks contain 10, 14, and 16 terminal iodides, respectively. Methylammonium cations balance the formal charges of Pb(II) and iodide in each cluster. The atomic positions of PB2 coincide with a subset of PB4, and those of PB3 with subsets of the six- and twelve-Pb parent structures. Both the framework connectivity and its termination vary across the series, so energy differences cannot be attributed to the number of Pb centers alone.

For each system, the same active-space Hamiltonian is used for all quantum-derived and classical source comparisons and for the corresponding full-CAS reference calculations.  Active-space selection is therefore held fixed throughout the source-attribution experiments.

PB2, PB3, and PB4 use CAS(4e,8o), CAS(6e,12o), and CAS(8e,16o), respectively.  The frozen Hamiltonians were constructed from saved restricted Hartree--Fock orbitals, with density fitting applied during Hamiltonian reconstruction and a common orbital-selection rule.  For a model containing $N_{\mathrm{Pb}}$ lead atoms, the active occupied space comprises the highest $N_{\mathrm{Pb}}$ occupied canonical orbitals; the active virtual space comprises $3N_{\mathrm{Pb}}$ orbitals from a Pb~6p atomic valence active space (AVAS) construction with threshold 0.2 and canonicalization enabled.\cite{Sayfutyarova2017AVAS}  The remaining occupied orbitals form the doubly occupied frozen core.  The Supporting Information gives the occupied orbital indices and the conventions used to construct the Hamiltonian.
For the hardware comparison, we split each measured bit string into two equal register halves and use them as determinant labels in the selected-CI calculation. Replacing the input distribution at fixed Hamiltonian, acquisition rule, and final dimension measures how the initializer affects the energy error.

\begin{figure}[htbp]
\centering
\includegraphics[width=0.98\textwidth]{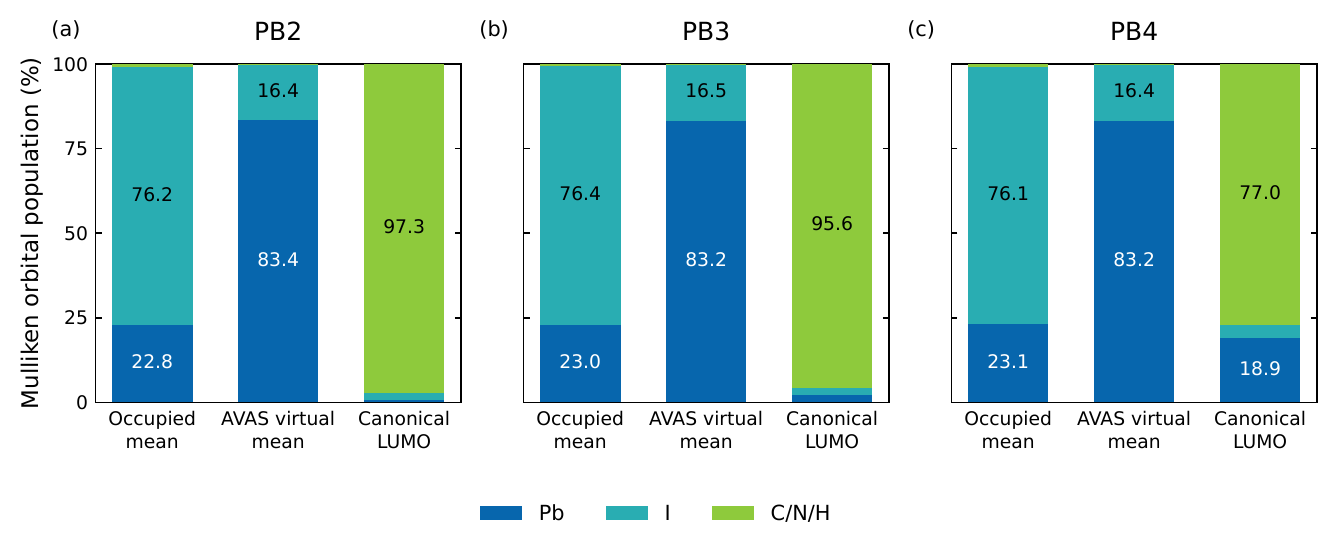}
\caption{Chemical character of the reconstructed active spaces. Bars show Mulliken orbital populations on Pb (blue), I (cyan), and C/N/H (green). The occupied and AVAS-virtual bars are arithmetic means over $N_{\mathrm{Pb}}$ and $3N_{\mathrm{Pb}}$ orbitals, respectively; the third bar shows the single canonical LUMO for comparison. Individual-orbital values and the coefficient-validation procedure are given in the Supporting Information.}
\label{fig:orbital-character}
\end{figure}

For an independent ideal-sampling comparison, we construct one-layer LUCJ circuits directly in the active-orbital basis of each Hamiltonian. Recomputing the active integrals and frozen-core constant from the orbital coefficients reproduces every checked Hamiltonian component to within $10^{-7}\,\Eh$. Fixed-basis CCSD amplitudes initialize the circuit parameters. We compare ten independent ideal 10,000-shot samples per system with the classical diagonal initializer under the same EN procedure. The Supporting Information gives the orbital and qubit ordering and circuit construction.
Mulliken fragment populations computed from the archived coefficients provide a direct chemical check on the reconstructed spaces (Figure~\ref{fig:orbital-character}). The occupied active orbitals have mean I populations of 76.24\%, 76.40\%, and 76.09\% for PB2--PB4; the AVAS virtual orbitals have mean Pb populations of 83.39\%, 83.15\%, and 83.23\%, with less than 0.36\% mean C/N/H population. The canonical LUMO is concentrated on the surrounding methylammonium ions in Figure~\ref{fig:structure-hardware}: its C/N/H populations are 97.33\%, 95.58\%, and 77.01\%. Thus an energy-ordered virtual window and the Pb~6p-targeted space describe different electronic manifolds. This distinction motivates chemical orbital selection but does not render the excluded cation-localized states unphysical. Mulliken populations are basis-dependent descriptors; they do not constitute an excited-state charge-transfer analysis.

These spaces contain 16, 24, and 32 spin orbitals.  In a fixed $M_S=0$ sector, the determinant basis factorizes into
$N_\alpha$-occupied $\alpha$ strings and
$N_\beta$-occupied $\beta$ strings, with
$N_\alpha=N_\beta=N_e/2$.
Thus the complete dimensions are
\begin{equation}
  D_{\mathrm{CAS}}=
  \binom{N_o}{N_e/2}^2
  \in \{784,\,48{,}400,\,3{,}312{,}400\}.
  \label{eq:cas-dim}
\end{equation}

The electronic Hamiltonian in the active spatial-orbital basis is
\begin{equation}
  \hat H
  =
  E_{\mathrm{const}}
  +\sum_{pq,\sigma} h^{\mathrm{eff}}_{pq}
   a_{p\sigma}^{\dagger}a_{q\sigma}
  +\frac{1}{2}\sum_{pqrs,\sigma\tau}
   (pq|rs)\,
   a_{p\sigma}^{\dagger}
   a_{r\tau}^{\dagger}
   a_{s\tau}
   a_{q\sigma},
  \label{eq:hamiltonian}
\end{equation}
where $(pq|rs)$ denotes the non-antisymmetrized Coulomb electron-repulsion integral in chemists' indexing.  The implementation constructs the frozen-core density
\begin{equation}
  D_{\mathrm{core}}=2C_{\mathrm{core}}C_{\mathrm{core}}^{T},
\end{equation}
and the effective one-electron matrix
\begin{equation}
  h^{\mathrm{eff}}
  =
  C_{\mathrm{act}}^{T}
  \left(
  h^{\mathrm{AO}}
  +J[D_{\mathrm{core}}]
  -\frac{1}{2}K[D_{\mathrm{core}}]
  \right)
  C_{\mathrm{act}}.
  \label{eq:effective-h1}
\end{equation}
The scalar contribution is
\begin{equation}
  E_{\mathrm{const}}
  =
  E_{\mathrm{nuc}}
  +E_{\mathrm{core}}^{\mathrm{elec}},
\end{equation}
with
\begin{equation}
  E_{\mathrm{core}}^{\mathrm{elec}}
  =
  \operatorname{Tr}\!\left[D_{\mathrm{core}}h^{\mathrm{AO}}\right]
  +\frac{1}{2}
  \operatorname{Tr}\!\left[
  D_{\mathrm{core}}
  \left(
  J[D_{\mathrm{core}}]
  -\frac{1}{2}K[D_{\mathrm{core}}]
  \right)
  \right].
\end{equation}
The active-space two-electron tensor is generated by AO-to-MO transformation in PySCF and retained in chemists' indexing without antisymmetrization.  The same frozen Hamiltonian tensors and scalar contribution are used for the full-CAS references and all selected-space calculations for a given system.

Exact full-CAS singlet roots were recomputed from the frozen Hamiltonians used in the present analysis for PB2 and PB3.  Their $S_0$ energies are $-4317.381131012622\,\Eh$ and $-6279.878984646396\,\Eh$; the corresponding $S_1$ energies are $-4317.134234098208\,\Eh$ and $-6279.628584748699\,\Eh$.  For PB4, the cached exact $S_0$ energy is $-7850.031533195277\,\Eh$, independently reproduced within $7\times10^{-10}\,\Eh$ in the full-CAS density calculation; a matching full-CAS $S_1$ reference is not available for the frozen Hamiltonian used in the present analysis.  All PB4 excited-state or band-gap claims are therefore excluded.

\begin{table}[htbp]
\centering
\caption{Electronic-structure and sampling inventory. The gap is the neutral active-space singlet-root separation, not a periodic fundamental band gap.}
\label{tab:systems}
\small
\begin{adjustbox}{max width=\textwidth}
\begin{tabular}{llrrrrr}
\toprule
Model & Formula & Active space & Qubits & Full CAS dim. & Physical survival & $S_0$--$S_1$ (eV) \\
\midrule
PB2 & \clusterformula{C7H42I11N7Pb2}{\ensuremath{\mathrm{C_{7}H_{42}I_{11}N_{7}Pb_{2}}}} & CAS(4,8) & 16 & 784 & 0.481 $\pm$ 0.008 & 6.7184 \\
PB3 & \clusterformula{C10H60I16N10Pb3}{\ensuremath{\mathrm{C_{10}H_{60}I_{16}N_{10}Pb_{3}}}} & CAS(6,12) & 24 & 48,400 & 0.211 $\pm$ 0.040 & 6.8137 \\
PB4 & \clusterformula{C12H72I20N12Pb4}{\ensuremath{\mathrm{C_{12}H_{72}I_{20}N_{12}Pb_{4}}}} & CAS(8,16) & 32 & 3,312,400 & 0.107 $\pm$ 0.004 & -- \\
\bottomrule
\end{tabular}
\end{adjustbox}
\end{table}

Each system contributes ten independent hardware runs. The initialization study reuses these runs and their controls in 480 classical calculations per system (Section~\ref{sec:si-sources}). Each job provides 10,000 measurements in the computational basis from transpiled local-unitary-cluster-Jastrow-type circuits on the 156-qubit \texttt{ibm\_pittsburgh} backend.  LUCJ circuits provide a shallow, particle-conserving route to correlated fermionic states.\cite{Motta2023LUCJ}  The stored circuits measure 16, 24, or 32 logical bits; their depths are 176, 267, and 354, with 202, 438, and 762 two-qubit CZ gates, respectively.  For all thirty runs, the circuits and measurement histograms agree with the records retrieved from IBM Quantum Platform. The placement on the full device is shown in Figure~\ref{fig:structure-hardware}, and physical-qubit numbers and measurement maps are given in Figure~\ref{fig:si-hardware-layout}.
The reported circuit depths include measurement operations.

A measured determinant is called \emph{physical} when both spin halves have the target electron number.  No correction is made to the raw-count standard-SQD input unless the control definition explicitly requires it.  For AS-SQD initialization, the counts are postselected before the initial determinant distribution is constructed.  The physical-shot survival fraction decreases from $0.481\pm0.008$ for PB2 to $0.211\pm0.040$ for PB3 and $0.107\pm0.004$ for PB4.  This decline matters for attribution: as system size increases, an increasing fraction of the nominal quantum-shot budget is removed by a classical physicality filter.

Both experiments ultimately use a spin-string budget $B$.  Let $U_\alpha$ and $U_\beta$ be selected sets of $B$ strings for the two spin sectors.  The final determinant space is the Cartesian product
\begin{equation}
  \begin{aligned}
  \mathcal{S}(B)&=\{\lvert a\rangle\otimes\lvert b\rangle:
  a\in U_\alpha,\ b\in U_\beta\},\\
  |\mathcal{S}(B)|&=B^2.
  \end{aligned}
  \label{eq:product-space}
\end{equation}
All comparisons use this final dimension. The individual-determinant controls below use $B^2$ only as a count.  Thus ``fixed resource'' in the accuracy comparisons means \emph{fixed final selected-CI dimension}; it does not mean equal shots, CPU time, memory, candidate evaluations, or QPU duration.  PB2 uses $B=4,8,12,16,20,24,28$; PB3 and PB4 use $B=8,16,24,32,48,64$.  PB2 at $B=28$ is the full 784-dimensional CAS and is retained as a numerical check but not used as a discriminating endpoint.  At $B=64$, PB3 and PB4 use 4096 determinants, or 8.46\% and 0.124\% of their full spaces.

The present implementation chooses one concrete realization of \cref{eq:modular-framework}.  The initializer forms a common spin-string pool of size $B_0=4$ for PB2 and $B_0=8$ for PB3/PB4.  For a physical determinant distribution $p(a,b)$, measured or constructed weights are pooled over the two spin sectors as
\begin{equation}
  w(u)=\frac{1}{2}\left[\sum_b p(u,b)+\sum_a p(a,u)\right].
  \label{eq:pooled-marginal}
\end{equation}
The highest-weight strings define the initial common pool.  This construction intentionally does not use the measured $\alpha$--$\beta$ pairing after marginalization.

The projected Hamiltonian is then diagonalized in the current product space.  The candidate generator $\mathcal G$ applies Hamiltonian-allowed connections to at most 80 determinants with the largest current amplitudes.  The acquisition function $a_\theta$ is defined as the magnitude of a ground-state Epstein--Nesbet second-order contribution, used here only as a nonnegative ranking score, \cite{Epstein1926,Nesbet1955,Huron1973CIPSI}
\begin{equation}
  s(A)=
  \frac{\left|\sum_{I\in\mathcal{S}}H_{AI}c_I^{(0)}\right|^2}
       {\max\!\left(\left|E_0-H_{AA}\right|,10^{-8}\,\Eh\right)}.
  \label{eq:en-score}
\end{equation}
Candidate contributions are summed onto their constituent spin strings by $\mathcal P$; $\mathcal U$ adds the highest-ranked previously absent strings until the next requested $B$ is reached; and the $B^2$ Hamiltonian is diagonalized.  This is one ground-state acquisition rule, not the definition of AS-SQD.  HCI-type maximum-coupling screens, ASCI-type first-order amplitude estimates, ACI error controls, multistate combinations, and learned classifiers or rankers would change $a_\theta$ and possibly $\mathcal G$ while retaining the same outer framework.\cite{Holmes2016HCI,Tubman2016ASCI,Schriber2016ACI,Jeong2021ActiveLearning,Casier2026MLSCI,Nie2026RankSCI}  No state-averaged, measurement-confidence, regularization, or learned terms were used in the reported calculations.

\subsection{Comparative workflows and analysis}

We compare six initial sources while applying the same candidate generator, EN score, spin-string aggregation, budget updates, and final $B^2$ diagonalization:

\begin{enumerate}
  \item \textbf{quantum frequency}: physical hardware determinants with their measured frequencies;
  \item \textbf{support uniform}: the measured physical support with equal weights;
  \item \textbf{frequency shuffle}: the measured support and exact frequency multiset, with frequencies randomly permuted over determinants;
  \item \textbf{marginal product}: the independent product of the measured $\alpha$ and $\beta$ marginals;
  \item \textbf{uniform physical}: QPU-free uniform samples from the exact fixed-particle-number sector, using the same postselected shot count; and
  \item \textbf{classical diagonal}: a QPU-free ranking of paired determinants by $H_{AA}$.
\end{enumerate}
Each source is evaluated both without enlargement and with the fixed EN acquisition loop.  Stochastic alternatives are repeated ten times per hardware run.  These repeated constructions quantify conditional Monte Carlo variability; they are averaged before inference and are never counted as independent hardware observations.  Because \cref{eq:pooled-marginal} discards joint pairing, the quantum-frequency and marginal-product initializers are identical by construction in this implementation.  Their equality is a design check, not evidence that all joint information in the quantum counts is irrelevant; that feature is tested separately with standard SQD.

A separate experiment evaluates which features of the measured count dictionary influence standard SQD.  It retains the qiskit-addon-sqd recovery pipeline\cite{QiskitAddonSQD2026} and changes the counts before recovery.  Every run uses 100 samples per batch, five batches, at most ten recovery iterations, energy and occupation tolerances of $10^{-5}$, a carryover threshold of $10^{-4}$, and a final spin penalty of $0.2\,\Eh$.  The recovered space is reduced or expanded to the final dimension in \cref{eq:product-space} before the $S_0/S_1$ calculation.

The primary input, \qraw, is the unmodified hardware count dictionary, including strings outside the target particle-number sector.  It is compared with the following controls:
\begin{enumerate}
  \item \textbf{quantum physical only}: physical hardware frequencies deterministically rescaled to the original raw shot count;
  \item \textbf{support uniform}: raw measured support retained, with equal frequency assigned to each observed string;
  \item \textbf{frequency shuffle}: raw support and the exact frequency multiset retained, but frequencies randomly permuted;
  \item \textbf{half permutation}: empirical $\alpha$ and $\beta$ shot lists randomly re-paired, preserving both half marginals exactly while destroying their measured joint pairing;
  \item \textbf{uniform physical}: QPU-free independent uniform samples from the exact particle-number sector; and
  \item \textbf{classical diagonal}: QPU-free $\alpha$/$\beta$ product samples constructed from paired-determinant $H_{AA}$ Boltzmann weights with temperature $0.2\,\Eh$ and a 0.05 uniform mixture.
\end{enumerate}
For a direct cross-pipeline control we also import the classical-diagonal initializer followed by ground-state EN acquisition (\cen) and the quantum-frequency initializer followed by the same acquisition.  These rows have the same $B^2$ final dimension, but they are not standard-SQD recovery runs.  We therefore identify them as equal-output-dimension engineering comparisons, not as cases in which only the standard-SQD input has changed.

The primary endpoint is the absolute CASCI ground-state error
\begin{equation}
  \varepsilon_0=1000\,\left|E_0-E_0^{\mathrm{CASCI}}\right|\quad(\mha).
  \label{eq:error}
\end{equation}
The conventional $1.6\,\mha$ chemical-accuracy threshold is used as a descriptive benchmark, not as proof that the underlying cluster model is chemically complete.  For PB2 and PB3 we additionally report the absolute error in the neutral active-space $S_0$--$S_1$ separation in electronvolts.

The independent unit is one hardware run ($n=10$ per system).  For a primary input $q$, comparator $c$, and budget $B$, the paired effect is
\begin{equation}
  \Delta_{q-c}(B)=\frac{1}{10}\sum_{r=1}^{10}
  \left[\varepsilon_{0,q}(r,B)-\varepsilon_{0,c}(r,B)\right].
  \label{eq:paired-effect}
\end{equation}
Negative values favor the quantum input; positive values favor the comparator.  Ninety-five-percent intervals are obtained by 10,000 bootstrap resamples of the ten paired hardware runs.\cite{Efron1979Bootstrap}  Paired $t$ tests and Wilcoxon signed-rank tests are reported in the machine-readable tables, with Holm correction over the planned budget/comparator family.\cite{Holm1979}  The bootstrap intervals are used for directional classification.  An interval entirely below zero is labeled quantum-favored, one entirely above zero comparator-favored, and all others unresolved.  Differences smaller than $10^{-6}\,\mha$ are treated as numerical ties so that the PB2 full-CAS endpoint is not assigned a direction because of floating-point roundoff.

Accuracy matching does not equalize end-to-end resources.  We therefore retain the stage timers written by the completed workflows and decompose the recorded classical wall time as
\begin{align}
  T_{\mathrm{Std}} &= T_{\mathrm{recovery}}+T_{\mathrm{final\ diag}}+T_{\mathrm{other}},\\
  T_{\mathrm{EN}} &= T_{\mathrm{pre\text{-}solve}}+T_{\mathrm{candidate}}+T_{\mathrm{final\ diag}}+T_{\mathrm{other}}.
  \label{eq:runtime-decomp}
\end{align}
For EN search, pre-expansion solves and candidate scoring are cumulative through the reported budget, whereas final diagonalization is the solve in the final $B^2$ space.  Stochastic construction or sampling replicas are averaged within each hardware run before the ten run-level times are summarized.  These timers were collected on the recorded Google Colab software environment from cached Hamiltonians; the CPU model was not logged, and the code was written for validation rather than performance optimization.

The quantum acquisition record contains circuit depth, gate counts, 10 independent jobs, and 10,000 shots per job. A subsequent IBM Platform export independently supplies provider-reported usage for all thirty archived jobs: 5 s per job, 50 s per system, and 150 s in total. We report these values together with the 100,000 raw shots per system and postselection yields. Provider usage excludes queue waiting and does not by itself quantify complete workflow latency; it is therefore reported separately from the post-sampling timers, without a quantum--classical speedup claim.  The runtime analysis therefore reports where the measured classical workload occurs after the sample dictionary is available.

\subsection{Determinant selection and a bound on product-space fidelity}

We compared AS-SQD with fixed-count implementations of configuration interaction using a perturbative selection made iteratively (CIPSI) and heat-bath configuration interaction (HCI).\cite{Huron1973CIPSI,Garniron2019QP2,Holmes2016HCI,Sharma2017SHCI} Both start from the doubly occupied reference and consider all connected external determinants. CIPSI ranks individual determinants by \cref{eq:en-score}, and HCI uses $\max_I|H_{AI}c_I|$. We compare variational energies at equal dimension. The semistochastic HCI (SHCI) second-order correction is reported separately in the Supporting Information. A third calculation sums the same full EN scores over spin strings and retains their Cartesian product. To isolate the effect of this update, we also ran both EN updates from identical measured, ideal, and diagonal initial spaces.

Let $C_{ab}$ be the normalized full-CAS ground-state coefficients in the fixed orbital basis, with marginal weights $p_a=\sum_b|C_{ab}|^2$ and $q_b=\sum_a|C_{ab}|^2$. Sort each marginal in descending order. For any normalized state $\Phi$ supported on a product of $B$ strings per spin, the infidelity obeys
\begin{equation}
  1-|\langle\Psi_{\mathrm{CAS}}|\Phi\rangle|^2
  \ \geq\ L_B=\max\!\left\{\sum_{i>B}p_{(i)},\sum_{i>B}q_{(i)}\right\}.
  \label{eq:product-limit}
\end{equation}
By Cauchy--Schwarz, the squared overlap cannot exceed the weight of $C$ in the selected rows and columns. Even retaining all columns, the best $B$ rows omit the first tail in \cref{eq:product-limit}. Exchanging rows and columns gives the second. This bound allows different string sets for the two spins and arbitrary coefficients within the product. It requires a reference wave function for evaluation and constrains fidelity in the chosen basis, without setting an energy threshold.

\section{Results and Discussion}

\subsection{Correlation within the Pb--I active manifolds}

\begin{figure}[htbp]
\centering
\includegraphics[width=0.99\textwidth]{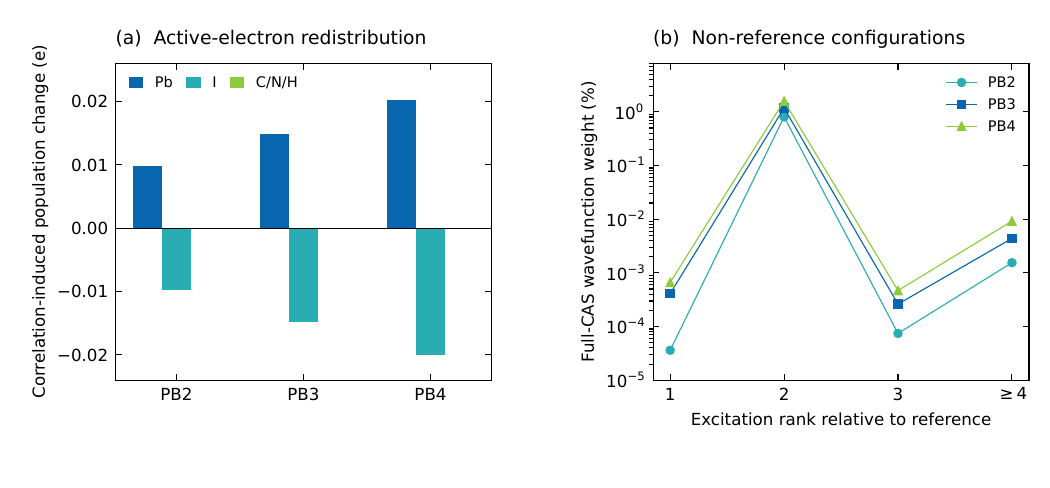}
\caption{Chemical content of the full-CAS ground-state correlation. (a) Change in active-electron Mulliken populations from the doubly occupied reference to the correlated ground state, with the frozen core held fixed. (b) Total CI probability grouped by excitation rank relative to the same reference; rank zero is omitted and the vertical scale is logarithmic. The reference weights are 99.19\%, 98.82\%, and 98.40\% for PB2--PB4.}
\label{fig:correlation-density}
\end{figure}

The full-CAS ground states quantify which electronic rearrangements determinant acquisition must recover (Figure~\ref{fig:correlation-density}). The doubly occupied reference carries 99.19\%, 98.82\%, and 98.40\% of the wavefunction weight for PB2--PB4. Double excitations account for more than 99.3\% of the remaining weight in every system. These models therefore probe recovery of a small but energetically significant correlation tail rather than a strongly multireference ground state. Configurations that are rarely measured can still be important because their coupling to the reference lowers the energy through second-order mixing.

Correlation increases the summed occupation of the Pb-rich active virtual block by 0.01620, 0.02375, and 0.03221 electrons. In a Mulliken partition of the correlated one-particle density, the Pb contribution increases by 0.00987, 0.01483, and 0.02023 electrons, predominantly balanced by depletion of the I contribution. The C/N/H changes are below $1.9\times10^{-4}$ electron in magnitude. Together with the orbital-character analysis, these results identify the recovered correlation as predominantly inorganic Pb--I electron redistribution. This is a ground-state density response within fixed geometries and frozen active spaces; its magnitude is basis dependent and does not determine an optical charge-transfer excitation or a bulk dielectric response.

\subsection{Finite-shot incompleteness and active subspace repair}

Postselection removes progressively more shots as the active space grows.  PB2 retains $4814\pm77$ of 10,000 shots per run, PB3 retains $2109\pm399$, and PB4 retains $1070\pm40$.  The mean numbers of distinct physical determinants are 105.6, 345.8, and 489.6, respectively.  Although PB4 exposes more unique physical determinants than PB2, they occupy only $0.0148\%$ of the 3,312,400-dimensional fixed-spin CAS.

Run-to-run variation also grows.  Among the 45 pairs of hardware runs per system, the mean physical-distribution total-variation distance is $0.0448\pm0.0138$ for PB2, $0.364\pm0.208$ for PB3, and $0.468\pm0.024$ for PB4.  Hence the ten jobs cannot be replaced statistically by one pooled count dictionary: pooling would erase the variation needed for a paired test and would exaggerate the effective sample size.

We first evaluate whether a specified acquisition rule improves the determinant space supplied by finite-shot measurements.  For PB4 at $B=64$, the unexpanded quantum-frequency initializer has $2.006\pm0.280\,\mha$ error; applying the EN acquisition loop lowers it to $0.300159\,\mha$ in the same 4096-dimensional final space, a 6.7-fold reduction in the mean absolute error.  The improvement is not restricted to quantum initialization.  Frequency-shuffled input improves from $3.421\pm0.402$ to $0.307517\pm0.002221\,\mha$, and classical-diagonal initialization improves from $0.459$ to $0.300159\,\mha$.  Uniform physical sampling remains poor even after EN acquisition ($359.2\pm194.4\,\mha$, compared with $750.6\pm66.8\,\mha$ without enlargement), showing that the acquisition loop repairs an informative compact initializer but does not make an arbitrary input equivalent to one that already reaches relevant regions.

\begin{figure}[htbp]
  \centering
  \includegraphics[width=0.99\textwidth]{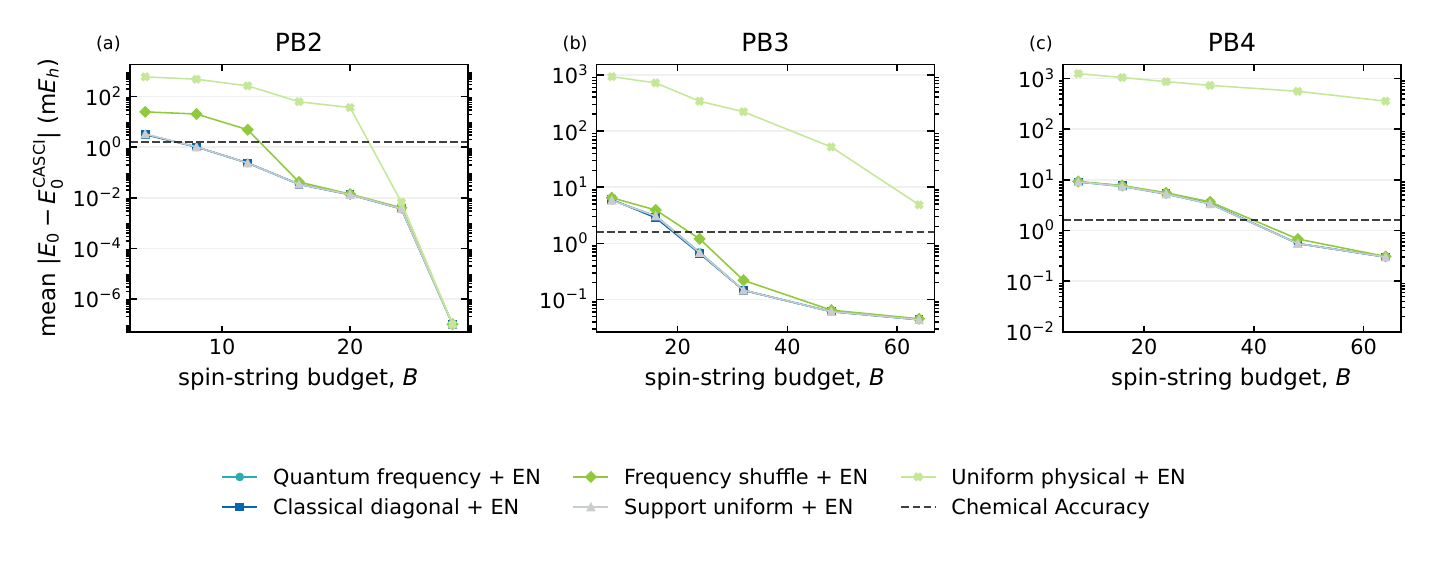}
  \caption{Ground-state error after the EN acquisition loop.  Every curve uses the same candidate generator, ground-state EN score, spin-string aggregation, budget updates, and final $B^2$ diagonalization; only the initial determinant source changes.  Points are means over ten independent hardware runs after averaging stochastic alternative constructions within run.  The dashed line is $1.6\,\mha$.  Several informed inputs converge at larger budgets. Errors below $10^{-7}\,\mha$ are plotted at $10^{-7}\,\mha$ on the logarithmic axis.}
  \label{fig:seed-study}
\end{figure}

\Cref{fig:seed-study} shows the complete budget dependence after the same EN acquisition.  For PB3 at $B=64$, quantum-frequency, marginal-product, support-uniform, and classical-diagonal initializers terminate at $0.043943\,\mha$; frequency shuffling gives $0.045608\pm0.000614\,\mha$, and uniform physical sampling gives $4.87\pm14.69\,\mha$.  PB2 reaches the full CAS at $B=28$, so all methods become numerically exact there.  The mean error first falls below $1.6\,\mha$ at $B=8$ for PB2 (64 determinants; 8.16\% of full CAS), $B=24$ for PB3 (576 determinants; 1.19\%), and $B=48$ for PB4 (2304 determinants; 0.0696\%).  These results demonstrate compact, budgeted expansion with the present EN rule; they do not identify EN as an optimal acquisition function.

\subsection{Attribution to quantum sampling and classical reconstruction}

Convergence toward the common large-budget result is not monotonic.  For PB4, quantum-frequency initialization is transiently better than classical diagonal ranking at $B=16$, 24, and 32, with paired effects of $-0.232$ [95\% bootstrap interval $-0.286,-0.170$], $-0.096$ [$-0.144,-0.046$], and $-0.081\,\mha$ [$-0.092,-0.064$], respectively.  At $B=48$ and 64 the methods are identical.  For PB3, the quantum-frequency initializer is better at $B=8$ ($-0.140\,\mha$, interval $-0.238,-0.046$), worse at $B=16$ ($+0.233\,\mha$, interval $+0.165,+0.307$), and tied from $B=32$ onward.  These crossovers do not support a general statement that either source dominates.  They show more specifically that, for this EN implementation, the initially useful quantum-derived ranking does not retain a growing advantage as the common acquisition loop adds determinants.

Before enlargement, source choice matters much more.  The PB4 values quoted above show that the quantum-derived initializer is more accurate than uniform sampling but is not the most accurate available input.  The common EN loop reduces the error for each informed initializer. At $B=64$, measured-frequency and diagonal inputs agree, while frequency shuffling leaves a small residual difference.  This convergence is itself enabled by the framework: replacing only the initializer would not be interpretable if candidate generation or scoring also changed.

Quantum- and classical-diagonal initializers attain the $1.6\,\mha$ milestones at the same or adjacent budgets.  The present AS-SQD implementation therefore provides a compact selected-CI construction, while the controlled source replacement shows that compactness alone does not identify the quantum stage as the source of the gain.

\begin{figure}[htbp]
  \centering
  \includegraphics[width=0.99\textwidth]{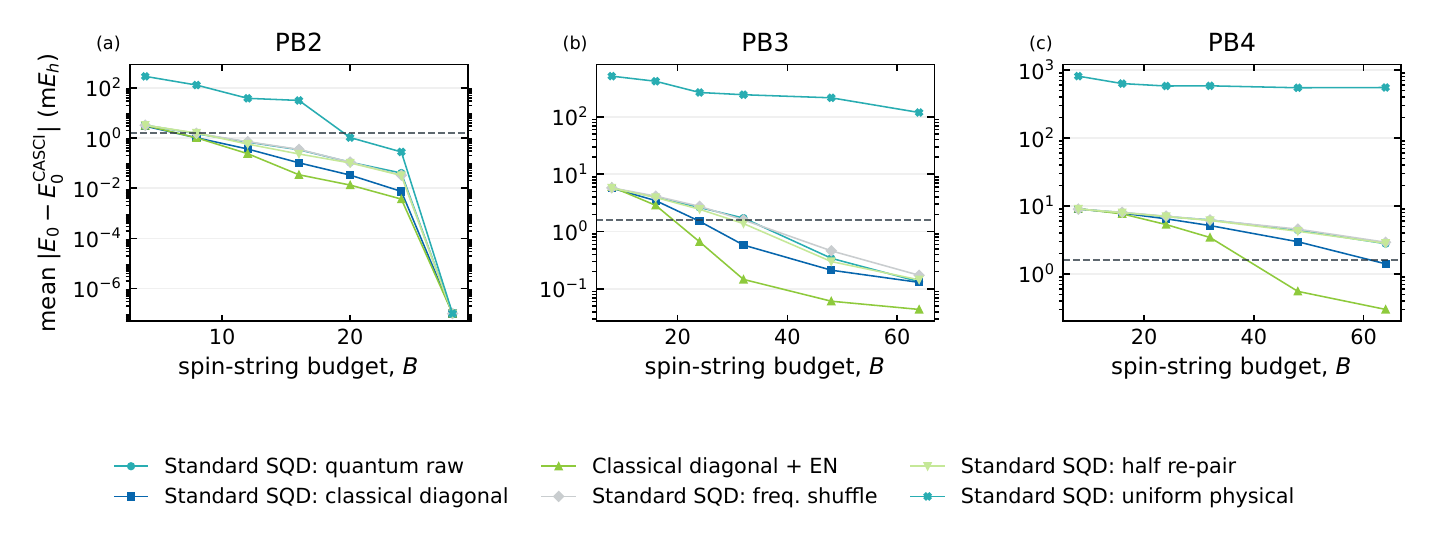}
  \caption{Standard-SQD controls evaluated at the same final selected-CI dimension.  All standard-SQD curves use identical recovery parameters and finish in exactly $B^2$ determinants.  The classical-diagonal + EN curve is a separate acquisition pipeline shown at the same output dimension, not a claim of equal end-to-end cost.  Errors below $10^{-7}\,\mha$ are plotted at $10^{-7}\,\mha$. Quantum raw counts outperform uniform physical sampling but do not outperform the Hamiltonian-informed classical inputs at the largest discriminating budgets.}
  \label{fig:standard-sqd}
\end{figure}

Standard SQD uses the joint raw bit-string distribution rather than only the pooled marginal used to initialize AS-SQD.  It is therefore the more direct test of whether the measured pairing discarded during AS-SQD initialization changes the final result.  
\Cref{fig:standard-sqd} shows that the raw quantum input again outperforms uniform physical sampling by large factors, yet does not beat the problem-informed classical inputs at the budgets that discriminate the methods.

For PB2 at $B=24$ (576 determinants), \qraw\ has $0.0402\pm0.0760\,\mha$ error.  The QPU-free diagonal-input standard SQD has $0.00743\pm0.00117\,\mha$, and the classical-diagonal initial set followed by EN acquisition has $0.00367\,\mha$.  At $B=28$ all methods span the complete CAS and converge to the same numerical energy.  For PB3 at $B=64$, the three errors are $0.1338\pm0.0312$, $0.1302\pm0.0114$, and $0.04394\,\mha$, respectively.  All are below the chemical-accuracy line, but there is no raw-quantum advantage over diagonal ranking.

PB4 provides the largest separation among the tested systems.  At $B=64$, \qraw\ has $2.786\pm0.528\,\mha$ error and does not reach the $1.6\,\mha$ threshold in any of the ten hardware runs.  QPU-free diagonal-input standard SQD gives $1.408\pm0.105\,\mha$, with nine of ten runs below the threshold.  Adding the fixed EN acquisition loop to the classical-diagonal initial set lowers the error further to $0.300159\,\mha$.  The corresponding selected space contains 4096 determinants, only 0.124\% of the full CAS, for all three methods.  This ordering cannot be attributed to a larger final CI matrix for the classical calculation.

\begin{table}[htbp]
\centering
\caption{Ground-state errors at the largest final-dimension budget that still discriminates the methods (PB2 uses $B=24$ because $B=28$ is the full CAS; PB3 and PB4 use $B=64$). AS-SQD rows use the same EN acquisition loop. Values are run-level mean $\pm$ sample standard deviation.}
\label{tab:key-results}
\small
\begin{adjustbox}{max width=\textwidth}
\begin{tabular}{rrrlr}
\toprule
Model & $B$ & $M=B^2$ (CAS fraction) & Method & Error (m$E_h$) \\
\midrule
PB2 & 24 & 576 (73.5\%) & AS-SQD, quantum-frequency init. & 0.0037 $\pm$ 0.0000 \\
PB2 & 24 & 576 (73.5\%) & AS-SQD, classical-diagonal init. & 0.0037 $\pm$ 0.0000 \\
PB2 & 24 & 576 (73.5\%) & Std. SQD, raw quantum counts & 0.0402 $\pm$ 0.0760 \\
PB2 & 24 & 576 (73.5\%) & Std. SQD, classical-diagonal counts & 0.0074 $\pm$ 0.0012 \\
PB3 & 64 & 4,096 (8.46\%) & AS-SQD, quantum-frequency init. & 0.0439 $\pm$ 0.0000 \\
PB3 & 64 & 4,096 (8.46\%) & AS-SQD, classical-diagonal init. & 0.0439 $\pm$ 0.0000 \\
PB3 & 64 & 4,096 (8.46\%) & Std. SQD, raw quantum counts & 0.1338 $\pm$ 0.0312 \\
PB3 & 64 & 4,096 (8.46\%) & Std. SQD, classical-diagonal counts & 0.1302 $\pm$ 0.0114 \\
PB4 & 64 & 4,096 (0.124\%) & AS-SQD, quantum-frequency init. & 0.3002 $\pm$ 0.0000 \\
PB4 & 64 & 4,096 (0.124\%) & AS-SQD, classical-diagonal init. & 0.3002 $\pm$ 0.0000 \\
PB4 & 64 & 4,096 (0.124\%) & Std. SQD, raw quantum counts & 2.7864 $\pm$ 0.5278 \\
PB4 & 64 & 4,096 (0.124\%) & Std. SQD, classical-diagonal counts & 1.4082 $\pm$ 0.1050 \\
\bottomrule
\end{tabular}
\end{adjustbox}
\end{table}

\begin{figure}[htbp]
  \centering
  \includegraphics[width=0.99\textwidth]{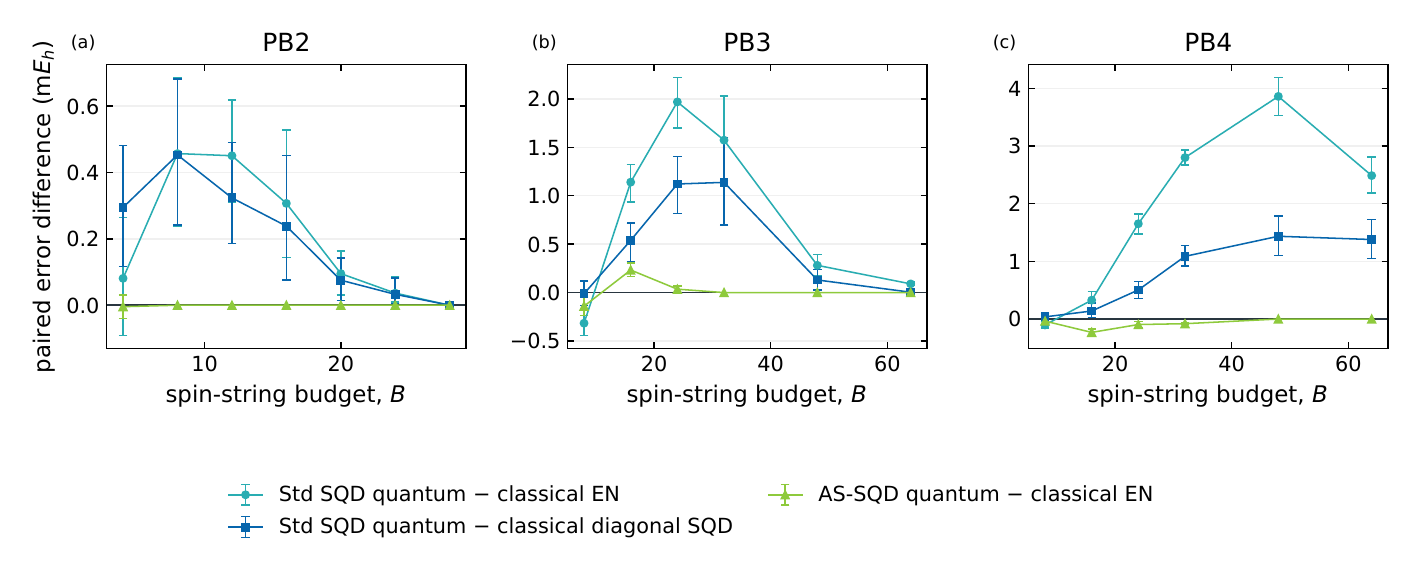}
  \caption{Paired quantum-minus-classical ground-state error effects. Negative values favor the quantum input; positive values favor the classical comparator. Error bars are 95\% bootstrap intervals over ten paired hardware runs. Green triangles compare quantum-derived and classical-diagonal initial sets under the same EN acquisition loop. Cyan circles compare raw-count standard SQD with classical EN acquisition; blue squares compare it with classical-diagonal standard SQD, at the same final selected-CI dimension. Small-budget quantum benefits are transient, whereas larger resolved effects predominantly favor the classical searches.}
  \label{fig:paired-effects}
\end{figure}

Because all methods reuse the same ten hardware-run labels, we analyze paired differences rather than relying on overlapping marginal error bars.  
\Cref{fig:paired-effects} plots quantum-minus-classical error.  The standard-SQD contrast with \cen\ is positive at five of seven PB2 budgets, five of six PB3 budgets, and five of six PB4 budgets by the directional bootstrap rule.  The single quantum-favored budgets for PB3 and PB4 are both the smallest ($B=8$); the effect reverses at every subsequent resolved budget.  Against QPU-free diagonal-input standard SQD, raw quantum standard SQD is never quantum-favored by a complete paired interval: the classical control is favored at six PB2, four PB3, and five PB4 budgets, with the remainder unresolved or saturated.

The comparison with uniform physical sampling gives the opposite result.  Raw-count SQD is quantum-favored at six of seven PB2 budgets and at all six PB3 and PB4 budgets; the remaining PB2 point is the full-CAS tie.  This comparison verifies that the recovery calculation remains sensitive to structure in the hardware distribution.  The absence of a persistent hardware advantage is therefore not caused by an SQD implementation that ignores its input; rather, the relevant structure is reproduced or surpassed by the tested Hamiltonian-aware classical constructions on these instances.

Frequency and pairing ablations reveal less robust channels.  Against a frequency-shuffled raw distribution, quantum raw is favored at one PB2 and two PB3 budgets, at no PB4 budget, and is otherwise unresolved under the bootstrap rule.  Against half-permutation, which preserves both empirical spin-half marginals exactly while destroying their joint pairing, no budget for any system is quantum-favored; all 19 tested budgets are unresolved after the numerical-tie tolerance.  The data therefore do not resolve a persistent benefit from measured $\alpha$--$\beta$ pairing.  This is an absence of detected evidence under ten hardware runs, not proof that pair correlations are irrelevant in general.

These source-replacement results complement the recent LUCJ-initialization analysis of Jones et al.\cite{Jones2026LUCJInitialization}
Jones et al.\ vary the preparation-level initialization of the LUCJ state, whereas the present source-replacement experiments vary the sampled determinant input while holding the downstream acquisition or recovery procedure fixed.
The two studies therefore probe distinct stages of the hybrid workflow.
The present results show that the hardware distribution contains useful structure relative to uniform physical-sector sampling, while that structure does not produce a persistent accuracy advantage over the Hamiltonian-informed classical sources tested here.

\begin{table}[htbp]
\centering
\caption{Budget-level direction from paired 95\% hardware-run bootstrap intervals for standard SQD with raw quantum counts. A tolerance of $10^{-6}$ m$E_h$ treats full-CAS floating-point differences as ties. ``Quantum'' means the interval lies below zero for quantum-minus-control error; ``control'' means it lies above zero.}
\label{tab:evidence}
\small
\begin{adjustbox}{max width=\textwidth}
\begin{tabular}{llrrrr}
\toprule
Model & Comparator & Budgets & Quantum & Control & Unresolved \\
\midrule
PB2 & Classical diagonal + EN & 7 & 0 & 5 & 2 \\
PB2 & Classical diagonal SQD & 7 & 0 & 6 & 1 \\
PB2 & Frequency shuffle & 7 & 1 & 0 & 6 \\
PB2 & Half re-pairing & 7 & 0 & 0 & 7 \\
PB2 & Uniform physical & 7 & 6 & 0 & 1 \\
PB3 & Classical diagonal + EN & 6 & 1 & 5 & 0 \\
PB3 & Classical diagonal SQD & 6 & 0 & 4 & 2 \\
PB3 & Frequency shuffle & 6 & 2 & 0 & 4 \\
PB3 & Half re-pairing & 6 & 0 & 0 & 6 \\
PB3 & Uniform physical & 6 & 6 & 0 & 0 \\
PB4 & Classical diagonal + EN & 6 & 1 & 5 & 0 \\
PB4 & Classical diagonal SQD & 6 & 0 & 5 & 1 \\
PB4 & Frequency shuffle & 6 & 0 & 0 & 6 \\
PB4 & Half re-pairing & 6 & 0 & 0 & 6 \\
PB4 & Uniform physical & 6 & 6 & 0 & 0 \\
\bottomrule
\end{tabular}
\end{adjustbox}
\end{table}

The Holm-adjusted Wilcoxon tests do not reach 0.05 for any contrast, reflecting the discreteness of a signed-rank test with ten paired observations and the number of planned comparisons.  Many paired $t$ tests do survive Holm correction, including the large PB4 disadvantages of raw quantum SQD; both sets of $p$ values are supplied rather than selecting one post hoc.  Our textual claims rely on effect direction, magnitude, and bootstrap intervals and should be read as evidence on these frozen runs, not as asymptotic scaling laws.

\subsection{Independent validation with an explicit orbital-to-circuit map}

The new circuits provide a complementary test in which the sampled state and the selected-CI Hamiltonian share a recorded orbital basis. Their ideal variational energy errors are 4.360, 0.927, and 4.055~$\mha$ for PB2--PB4. A direct PySCF contraction independently reproduces all three state energies to below $10^{-9}\,\Eh$; for PB2, full native-gate statevector simulation also reproduces the sector-state representation with fidelity greater than $1-10^{-8}$.

With four initial spin strings for each source and an identical subsequent EN procedure, the ideal-count and diagonal classical inputs reach the same final errors: below $10^{-6}\,\mha$ for PB2 at the full-CAS budget, $0.04579\,\mha$ for PB3, and $0.30015\,\mha$ for PB4 at $B=64$ (Figure~\ref{fig:si-matched-validation}). Source-dependent differences occur at smaller budgets and do not consistently favor ideal sampling. We compare sources within each protocol. The hardware analysis sums candidate scores for each spin string using up to 80 parent determinants and a denominator floor of $10^{-8}\,\Eh$. The ideal analysis takes the maximum score per string using up to 500 parents and a floor of $10^{-6}\,\Eh$. The budget schedules also differ, with PB4 starting at eight strings in the hardware analysis and four in the ideal analysis. Only the new circuits establish the orbital correspondence in Section~\ref{sec:matched-validation}. We therefore interpret the archived bit strings as initialization labels and keep the two comparisons separate. 

The selected-space density supplies a complementary chemical test. At the final budgets, the deterministic EN spaces reproduce the full-CAS correlation-induced Pb population increase with absolute errors of $2.8\times10^{-8}$, $2.25\times10^{-4}$, and $1.60\times10^{-3}$ electron for PB2--PB4. For PB4, the 4096-determinant space recovers 92.1\% of this population change, compared with 96.93\% of the correlation energy. Thus substantial compression preserves most of the inorganic density response, while the unequal recovery fractions show why an energy criterion alone cannot quantify the error in a chemical population descriptor. Detailed densities and spin diagnostics are supplied in the Supporting Information.

Stretching one terminal Pb--I bond in PB2 reversed the ordering of the two initializers (Section~\ref{sec:si-stretch}). At 16 determinants, the mean ideal-sample error exceeded the diagonal error at 2.970~\AA{} (3.584 versus $3.176\,\mha$) but was smaller at 5.940~\AA{} (8.919 versus $14.538\,\mha$). At the longer distance, EN expansion to 256 determinants brought both errors to $0.205\,\mha$. The reference weight fell from 99.2\% to 86.0\%, yet the second and third natural orbital occupations remained above 1.990 and below 0.005, respectively. This scan probes geometry sensitivity without orbital relaxation in a predominantly closed-shell regime.

\subsection{Which configurations fit within the determinant budget?}

The loss of sensitivity to initialization leaves a measurable dependence on how the selected space is built. For PB4, both individual-determinant methods first reach $1.6\,\mha$ accuracy at 576 determinants on the tested grid, compared with 2304 for AS-SQD. At 4096 determinants, CIPSI and HCI give variational errors of $0.0704$ and $0.0896\,\mha$, respectively (\cref{tab:ci-controls}). Their wave functions recover 98.5\% and 95.7\% of the full-CAS increase in the Pb Mulliken population. With the same reference and all parents, the EN product recovers 93.5\%. These differences concern a small redistribution of $0.0202$ electron within the active space.

\begin{table}[htbp]
\centering
\caption{Ground-state errors in $\mha$ at equal determinant count $M$. The two AS-SQD columns use measured frequencies (mean over ten runs) or diagonal energies. The last three columns start from one reference determinant and use all parents. Product EN selects spin strings, whereas CIPSI and HCI select individual determinants. All entries exclude perturbative energy corrections.}
\label{tab:ci-controls}
\small
\begin{tabular}{lrrrrrr}
\toprule
& & \multicolumn{2}{c}{AS-SQD} & \multicolumn{3}{c}{Single reference start} \\
\cmidrule(lr){3-4}\cmidrule(lr){5-7}
Model & $M$ & Measured & Diagonal & Product EN & CIPSI & HCI \\
\midrule
PB2 & 256 & 0.0343 & 0.0343 & 0.0310 & 0.0013 & 0.0028 \\
PB2 & 576 & 0.0037 & 0.0037 & 0.0035 & $1.48\times10^{-5}$ & $3.26\times10^{-4}$ \\
PB3 & 256 & 3.0995 & 2.8668 & 2.6918 & 0.2017 & 0.1937 \\
PB3 & 4096 & 0.0439 & 0.0439 & 0.0409 & 0.0016 & 0.0045 \\
PB4 & 256 & 7.4267 & 7.6586 & 6.7396 & 2.3287 & 2.3324 \\
PB4 & 4096 & 0.3002 & 0.3002 & 0.2700 & 0.0704 & 0.0896 \\
\bottomrule
\end{tabular}
\end{table}

Starting both EN updates from the same configurations separates the update from the choice of reference. With all parents retained and no spin penalty, the PB4 hardware-derived initial spaces give mean errors of $0.2700\,\mha$ for the product and $0.0705\,\mha$ for individual selection at $B=64$. Individual selection reduces the error by $0.1995$--$0.1996\,\mha$ in each of the ten runs. The independent orbital-mapped ideal samples give the same ordering ($0.2700$ and $0.0705\,\mha$, respectively). At $B=16$, the PB4 mean difference between measured and diagonal inputs changes from $-0.276\,\mha$ for the product to $+0.010\,\mha$ for individual selection. Thus even the direction of the small-budget source effect can depend on the update.

\begin{figure}[htbp]
\centering
\includegraphics[width=\textwidth]{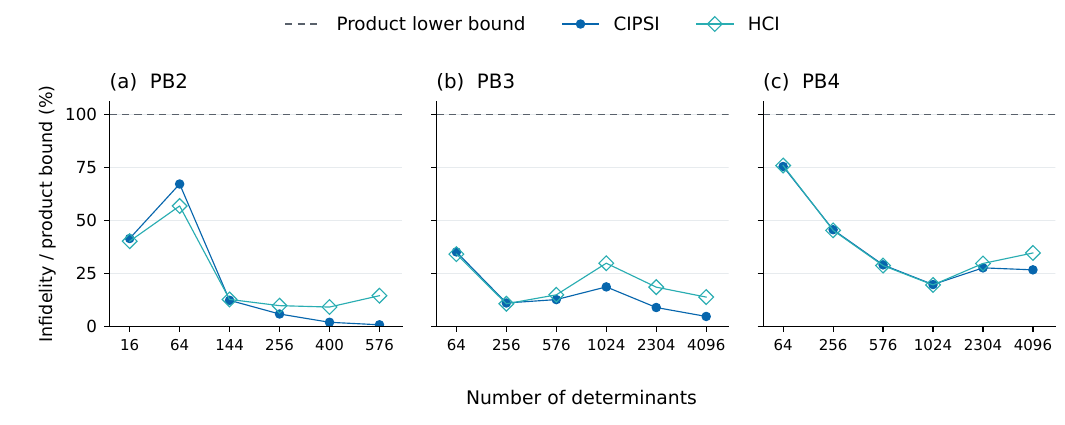}
\caption{Infidelity relative to the minimum loss guaranteed by \cref{eq:product-limit} for (a) PB2, (b) PB3, and (c) PB4. The dashed line marks $L_B$ at each determinant count $B^2$. Points below the line indicate higher fidelity than any square product of that size can achieve. The horizontal positions label discrete budgets. The full PB2 space has $L_B=0$ and is omitted. Table~\ref{tab:all-ci} gives the absolute values.}
\label{fig:fidelity}
\end{figure}

Can better sampling overcome the restriction to a product space? Figure~\ref{fig:fidelity} compares each infidelity with the lower bound for any $B\times B$ product in the same orbitals. Both CIPSI and HCI fall below the bound at all 18 sizes tested across the three clusters short of full CAS. These 36 comparisons use the full-CAS coefficients directly and are independent of the statistical tests on sampled inputs. Even the closest result, HCI for PB4 at 64 determinants, reaches only 75.8\% of the bound. At 4096 determinants in PB4, the bound is $2.27\times10^{-4}$, whereas CIPSI and HCI give $6.05\times10^{-5}$ and $7.85\times10^{-5}$ (26.7\% and 34.6\% of the bound). No choice of sampled strings can close this fidelity gap at fixed product size and orbital basis.

Changing only the final update shows how this constraint affects a chemical observable. For each of ten ideal PB4 samples, we kept the same 2304 determinants and used the same EN scores to add 1792 more, either by expanding the product or by selecting individual determinants (Section~\ref{sec:si-update}). Minimizing the unshifted Hamiltonian in both final spaces reduced the mean energy error by 72.1\%, from $0.2700$ to $0.0754\,\mha$, with individual selection. Recovery of the correlation-induced increase in the Pb Mulliken population rose from 93.5\% to 98.2\%. The product error here differs from $0.30015\,\mha$ above because the earlier calculation optimized a spin-penalized state. Diagonal initialization gave a similar improvement.

In a separate timing test with all parents retained and measured inputs, median times were 0.980~s for product selection, 0.993~s for switching only at the last update, and 1.001~s for individual selection throughout. The common-reference CIPSI and HCI controls took 1.045 and 1.107~s. These timings cover initialization, selection, and diagonalization in one implementation and exclude integral and connectivity setup, sampling, and perturbative corrections (Section~\ref{sec:si-update}).

\subsection{Excitation diagnostics, computational cost, and scope}

Although acquisition is optimized only for the ground state, the resulting selected spaces can also be tested against the saved neutral $S_0$--$S_1$ separations.  The PB2 and PB3 full-CAS values are 6.7184 and 6.8137 eV.  At PB3 and $B=64$, the mean absolute gap errors are 0.0638 eV for raw-count standard SQD, 0.0600 eV for diagonal-input standard SQD, and 0.0532 eV for both quantum- and classical-initialized EN acquisition.  PB2 becomes exact when the full $B=28$ space is used.  This agreement indicates that compact spaces selected for ground-state accuracy retain information relevant to a second neutral root; it is an excitation-energy diagnostic, not a state-balanced optimization.  A state-averaged acquisition rule and a PB4 exact excited-state reference are required for a stronger excited-state assessment.\cite{Barison2025ExcitedSQD}

\begin{figure}[htbp]
  \centering
  \includegraphics[width=0.99\textwidth]{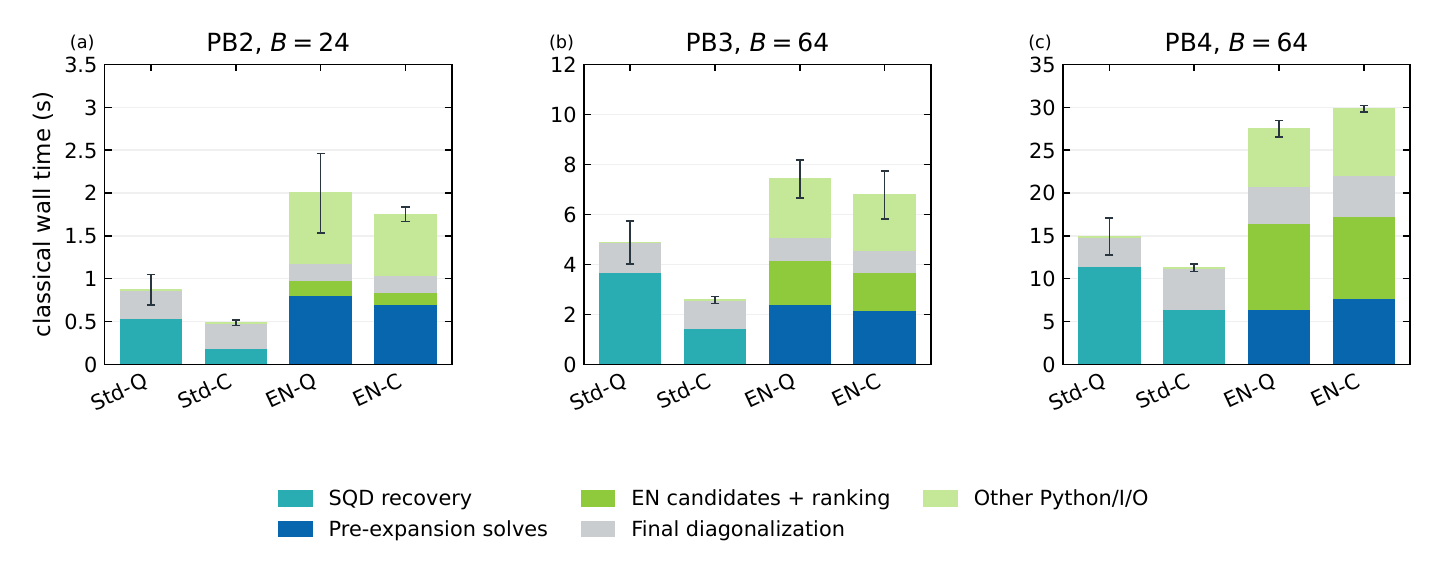}
  \caption{Empirical post-sampling classical wall-time decomposition at the largest discriminating budget.  Bars are means of ten hardware-run-level observations; error bars are sample standard deviations of total time.  Std-Q and Std-C denote standard SQD with raw quantum and classical-diagonal inputs; EN-Q and EN-C denote the fixed EN acquisition loop initialized from quantum frequencies or classical diagonal ranking. The bars exclude provider queueing and QPU usage; the separately recovered IBM usage is 50 s per system for all ten acquisition jobs.}
  \label{fig:runtime}
\end{figure}

\Cref{fig:runtime} separates the measured post-sampling wall time at the largest discriminating budget.  Standard SQD with raw quantum counts requires $0.87\pm0.18$, $4.88\pm0.86$, and $14.91\pm2.16$ s for PB2, PB3, and PB4, respectively.  Its recovery stage grows from $0.54$ s on PB2 to $11.47$ s on PB4 and is the dominant recorded component for the largest system.  Replacing the input by classical diagonal counts lowers the PB4 standard-SQD total to $11.27\pm0.45$ s, mainly because the recorded recovery time decreases to $6.47$ s; the final 4096-dimensional root evaluation is comparable ($4.79$ s).

Relative to standard SQD, the two AS-SQD pipelines improve accuracy at the same final dimension and take longer in the present implementation.  Their PB4 totals are $27.49\pm0.96$ s for the quantum-frequency initial set and $29.81\pm0.39$ s for the classical-diagonal initial set.  Candidate generation and ranking alone require approximately 10 s after scoring roughly $5.1\times10^5$ connected determinant events, while the final diagonalization requires $4.35$--$4.79$ s.  Thus the final projected eigenproblem is not the only recorded classical bottleneck: configuration recovery in standard SQD and candidate construction in active search are at least as important on this finite test.

These values are an empirical decomposition, not a speedup result.  The four pipelines were implemented for validation rather than matched low-level optimization. An independently retrieved IBM Platform workload export matches all thirty job identifiers and reports 5 s of provider usage per job, or 50 s per system. These usage values are distinct from queue waiting and are not a complete end-to-end timing measurement.  The quantum workload that can be stated exactly is ten 10,000-shot jobs per system.  Postselection converts those 100,000 raw shots to 48,138, 21,089, and 10,701 physical shots for PB2, PB3, and PB4.  An end-to-end resource claim would additionally require consistent accounting for state preparation, compilation, queue waiting, and classical processing, alongside both raw and physically usable shots.

The methodological advance evaluated in this Article is the combination of active acquisition in spin-factorized molecular determinant spaces with controlled source attribution; the EN expression itself is an established SCI ingredient.  Here the EN denominator and second-order numerator provide a reproducible acquisition rule for repairing a determinant space initiated from finite hardware measurements.
\cite{Epstein1926,Nesbet1955,Huron1973CIPSI,Garniron2019QP2}
By separating candidate generation, ranking, representation-level aggregation, updating, and stopping, the formulation permits alternative acquisition rules to be compared under the same outer calculation.  Heat-bath screens, first-order amplitude estimates, target-error controls, state-averaged scores, and learned rankers are therefore extensions of the acquisition function rather than retrospective explanations of the present results.
\cite{Tubman2016ASCI,Holmes2016HCI,Schriber2016ACI,Schriber2017ExcitedACI,Jeong2021ActiveLearning,Nie2026RankSCI,Zeni2026ClassifierSQD}

The attribution analysis is a distinct result.  Hardware counts consistently contain more useful structure than a uniform fixed-particle-number null, showing that the SQD workflows respond to information in the measured distribution.  That observation alone does not identify a quantum-specific accuracy contribution: after the same EN acquisition, or under the matched standard-SQD recovery controls, the tested Hamiltonian-informed classical constructions match or exceed the hardware-derived inputs at most resolved larger budgets.  The transient quantum-favored points are therefore reported as finite-budget initializer effects rather than as evidence of a persistent advantage.

The chemical scope of the calculation is the correlated inorganic manifold selected within charge-neutral, methylammonium-terminated Pb--I clusters. To quantify correlation recovery consistently, we define $E_{\mathrm{det}}=\langle\Phi_0|\hat H_{\mathrm{frozen}}|\Phi_0\rangle$ for the doubly occupied active reference determinant and $\Delta E_{\mathrm{corr}}=E_{\mathrm{det}}-E_0^{\mathrm{CAS}}$. The values are 4.849, 7.251, and 9.784~$\mha$ for PB2--PB4. At the largest discriminating budgets, EN acquisition recovers 99.92\%, 99.39\%, and 96.93\% of this active-space correlation using 576, 4096, and 4096 determinants, respectively. The percentage refers only to correlation within each frozen Hamiltonian; it excludes the effects of omitted orbitals, basis incompleteness, SOC, and environmental relaxation. In particular, the reference determinant is evaluated with the same reconstructed integrals as the selected-CI and full-CAS energies, rather than mixing a saved SCF energy with a density-fitted Hamiltonian.

The PB2--PB4 comparison couples an increase in determinant-space size to a common inorganic orbital-selection prescription across related Pb--I cluster motifs.
It therefore extends finite-shot subspace analysis from abstract spin models to chemically structured molecular Hamiltonians.
PB4 retains 10.7\% of the nominal shots after particle-number postselection, and its observed physical support covers 0.0148\% of the full fixed-spin CAS.
The acquired 4096-determinant space covers 0.124\% of that CAS and reaches $0.300\,\mha$ error.
Together, the orbital populations and correlation-recovery fractions show that the acquired spaces recover most of the correlation assigned to the Pb--I manifold while retaining a much smaller configuration basis. The neutral-root test additionally probes the transfer of a ground-state-selected space to another singlet root. It does not identify an optical transition: transition densities, oscillator strengths, explicit SOC, and solvent response are outside the present calculation. A chemically predictive extension would compare acquisition errors in relative energies along a common structural or coordination perturbation, keeping the active-space definition consistent across that perturbation.

The fixed-count CIPSI and HCI calculations test the choice of variational space. Their adaptive cutoffs and exhaustive candidate generation preclude direct timing comparisons with optimized production solvers. The product structure can also simplify Hamiltonian contractions, so a gain in fidelity per determinant need not imply a lower computational cost.
When downstream acquisition or recovery and the final selected-space dimension are held fixed, the hardware-derived source does not retain a persistent accuracy advantage over the Hamiltonian-informed classical constructions tested here.
Equal final $B^2$ dimension also does not equalize shots, candidate evaluations, memory, CPU time, or QPU duration.
The recorded timings consequently support a post-sampling workload decomposition, not a quantum--classical speedup claim.

The conclusions are further limited to three related cluster Hamiltonians, one backend, one stored circuit family, and ten hardware runs per system.  Postselection yield decreases with system size; the PB4 exact $S_1$ reference is unavailable; and the frozen molecular models omit periodicity, charged sectors, explicit solvation, basis-set convergence, geometry uncertainty, and explicit SOC in the active-space calculation.  A stronger chemistry study will require state- or property-balanced acquisition across geometries and environments, together with end-to-end resource accounting.  These limitations bound the present claim without changing the demonstrated result: a declared acquisition rule can repair a compact finite-shot SQD space, while controlled source replacement quantifies the influence of the archived initial distributions after classical subspace construction.

\section{Conclusions}

Finite-shot SQD can omit configurations that materially affect a low-energy projected solution.  We treated this error source through active determinant acquisition in spin-factorized molecular spaces and evaluated a ground-state EN implementation using archived 16--32-qubit samples as fixed determinant-label initializers for lead--iodide precursor Hamiltonians, together with a separate ideal-sampling experiment that explicitly links the preparation circuits to the molecular orbitals.  For PB4, the procedure reaches $0.300\,\mha$ ground-state error with 4096 determinants, 0.124\% of the full CAS, and recovers 96.93\% of the correlation within the frozen active Hamiltonian. Fragment populations verify that the same inorganic orbital character is retained across the three cluster models. Full-CAS densities further associate the recovered correlation with predominantly double excitations and a small redistribution from I to Pb within this manifold. The PB2/PB3 selected spaces also retain useful accuracy for a secondary neutral-root diagnostic.

The explicit acquisition loop also enables source attribution.  Hardware samples outperform uniform physical-sector sampling, but the measured initializer does not retain a persistent accuracy advantage over the tested Hamiltonian-informed classical constructions when downstream selection is held fixed.  Configuration recovery and candidate scoring account for substantial portions of the recorded post-sampling workload. State-balanced acquisition and complete quantum--classical resource accounting remain necessary for extending the present ground-state analysis to excitation energies and end-to-end efficiency. In all 18 comparisons below full CAS, individual selection exceeded the product fidelity bound. AS-SQD can refine existing samples without further measurements. For these clusters, classical selection alone gave comparable or higher accuracy at fixed dimension.

\section*{Data Availability Statement}

The Hamiltonians, circuits, and measurement counts are available in the NEDO-S2 repository.\cite{NEDOS2Data2026} Computational details, numerical comparisons, and validation results are given in the Supporting Information following the references.

\section*{Author Information}

\noindent\textbf{Corresponding Author}\par\smallskip
\noindent\textbf{Rinka Miura} -- Department of Applied Chemistry, Kobe City College of Technology, Kobe, Hyogo 651-2194, Japan. Email: \href{mailto:acdccit5@gmail.com}{acdccit5@gmail.com}

\medskip
\noindent\textbf{Authors}\\*[\smallskipamount]
\textbf{Takashi Tsuchiya}\par
\noindent\textbf{Hideyuki Kishida}\par
\noindent\textbf{Tsubasa Itoga} -- Department of Applied Chemistry, Graduate School of Engineering, Chiba Institute of Technology, Narashino, Chiba 275-0016, Japan\par
\noindent\textbf{Masahiko Kiminami}

\medskip
\noindent\textbf{Notes}\par\smallskip
\noindent The authors declare no competing financial interest.

\section*{Acknowledgments}
\begingroup
\catcode39=13\relax
\def'{\textquotesingle}
Part of the results of this research were obtained with support from the “NEDO Challenge, Quantum Computing "Solve Social Issues!"” by NEDO (New Energy and Industrial Technology Development Organization) under Japan's Ministry of Economy, Trade and Industry. The authors thank Prof. Norifumi Yamamoto of Chiba Institute of Technology for valuable discussions.
\endgroup

In preparing this manuscript, the authors used OpenAI Codex (GPT-6.3 Astra) and Claude Code (Fable 5.2) to assist with literature searches and with drafting and revising portions of the main text and Supporting Information. The authors reviewed all content drafted or revised with these tools and take full responsibility for the final manuscript.

\clearpage
\phantomsection
\addcontentsline{toc}{section}{References}
\nocite{Qiskit2026,ffsim2026,Li2018FastSHCI}
\bibliography{references}

\clearpage
\singlespacing
\setcounter{page}{1}
\renewcommand{\thepage}{S\arabic{page}}
\setcounter{section}{0}
\setcounter{equation}{0}
\setcounter{figure}{0}
\setcounter{table}{0}
\renewcommand{\thesection}{S\arabic{section}}
\renewcommand{\theequation}{S\arabic{equation}}
\renewcommand{\thefigure}{S\arabic{figure}}
\renewcommand{\thetable}{S\arabic{table}}
\renewcommand{\theHsection}{si.\arabic{section}}
\renewcommand{\theHsubsection}{\theHsection.\arabic{subsection}}
\renewcommand{\theHsubsubsection}{\theHsubsection.\arabic{subsubsection}}
\renewcommand{\theHequation}{si.\arabic{equation}}
\renewcommand{\theHfigure}{si.\arabic{figure}}
\renewcommand{\theHtable}{si.\arabic{table}}
\pdfbookmark[0]{Supporting Information}{supporting-information}
\begin{center}
  {\LARGE\bfseries Supporting Information\par}
\end{center}

\section{Scope of the Supporting Information}

This supplement describes the electronic-structure calculations, hardware sampling, determinant selection, statistical comparisons, timing measurements, and neutral excitation energies.

The control calculations are organized to distinguish three questions: whether hardware counts contain structure beyond a uniform physical-sector reference; whether measured support, frequency assignment, or spin-half pairing affects otherwise identical standard-SQD recovery; and whether a hardware-derived initial determinant set improves the final result relative to the tested Hamiltonian-informed classical construction when the subsequent candidate-generation and EN-selection procedure is held fixed.  The last comparison is specific to the stated classical comparator and is not a claim of classical inaccessibility.

\section{Software and data sources}
\label{sec:si-sources}

The electronic Hamiltonians, hardware measurements, and sampling circuits are available from the NEDO-S2 repository.\cite{NEDOS2Data2026}

For each cluster, the initialization study comprises 480 classical calculations based on ten hardware runs of 10\,000 shots each (Section~\ref{sec:si-counts}) and their controls. Each run defines a block with one realization each of measured-frequency, uniform-support, marginal-product, and diagonal-energy initialization, plus ten frequency shuffles and ten uniform physical-sector draws. This gives $10\times(4+10+10)=240$ initializations. Evaluating each with and without EN expansion gives 480 calculations per cluster. Successive budgets belong to the same calculation. Statistical comparisons use the ten paired blocks.  Calculations were performed with Python 3.12.13 on 64-bit Linux.  Principal package versions were ffsim 0.0.80, Matplotlib 3.11.0, NumPy 2.3.0, pandas 3.0.3, PySCF 2.13.1, Qiskit 2.4.2, qiskit-addon-sqd 0.12.1, qiskit-ibm-runtime 0.47.0, and SciPy 1.17.1.\cite{Sun2018PySCF,Qiskit2026,QiskitAddonSQD2026,ffsim2026}

\section{Cluster geometries and electronic structure}

PB2, PB3, and PB4 denote neutral methylammonium-terminated iodoplumbate clusters containing two, three, and four Pb centers, respectively. Their compositions are (MA)$_7$Pb$_2$I$_{11}$, (MA)$_{10}$Pb$_3$I$_{16}$, and (MA)$_{12}$Pb$_4$I$_{20}$, where MA denotes methylammonium (\clusterformula{CH3NH3+}{\ensuremath{\mathrm{CH_{3}NH_{3}^{+}}}}). These clusters follow the molecular representation used by Giorgi et al.\cite{Giorgi2016Clusters}

With a Pb--I connectivity cutoff of 3.5~\AA, each Pb center has six iodide neighbors. One iodide bridges the two \clusterformula{PbI6}{\ensuremath{\mathrm{PbI_{6}}}} units in PB2, two link the three Pb centers of PB3 into a chain, and four close the ring in PB4. The Pb--I distances span 2.848--3.161~\AA\ in PB2, 2.891--3.074~\AA\ in PB3, and 2.848--3.161~\AA\ in PB4. Adjacent Pb centers are separated by 6.107~\AA\ in PB2, 5.875--5.931~\AA\ in PB3, and 5.923--6.107~\AA\ in PB4.

Direct comparison of element identities and Cartesian positions shows that all 69 atoms of PB2 also occur in PB4. All 99 atoms of PB3 occur in a six-Pb cluster whose 171 atoms, in turn, form a subset of a twelve-Pb cluster. These positions coincide in the original coordinate frame. For each of PB2--PB4, the coordinates used in the self-consistent-field (SCF) calculation agree with the supplied geometry to within $10^{-8}$~\AA.

\begin{figure}[htbp]
\centering
\includegraphics[width=0.96\textwidth]{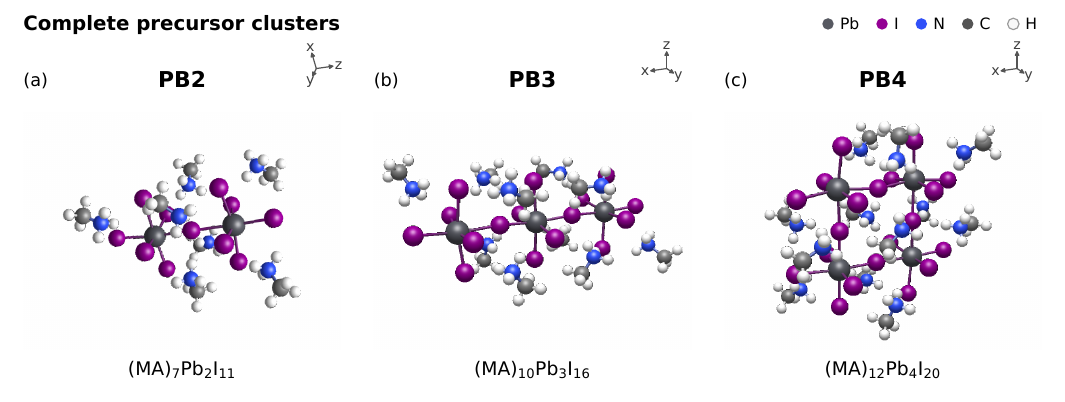}
\caption{Complete PB2, PB3, and PB4 clusters. MA denotes methylammonium (\clusterformula{CH3NH3+}{\ensuremath{\mathrm{CH_{3}NH_{3}^{+}}}}). The structures use a common scale and the orientations shown in Figure~2 of the main text, with the PB2 and PB3 lead backbones aligned. Gray, purple, blue, dark-gray, and white spheres denote Pb, I, N, C, and H, respectively. Pb--I connections join atoms within 3.5~\AA.}
\label{fig:si-structures}
\end{figure}

Figure~\ref{fig:si-structures} shows the fixed geometries used throughout the electronic-structure calculations.

We used the def2-SVP basis on all atoms and the associated def2 effective core potentials on Pb and I.\cite{Weigend2005Def2,Andrae1990ECP}

\subsection{Active-space selection and Hamiltonian convention}

We reconstructed the active Hamiltonians from the original restricted Hartree--Fock orbitals using density fitting. The occupied space comprises the highest $N_{\mathrm{Pb}}$ canonical occupied orbitals, with zero-based indices 224--225 in PB2, 325--327 in PB3, and 404--407 in PB4. For the virtual space, we applied atomic valence active space (AVAS) selection with a Pb $6p$ target and a threshold of 0.2.\cite{Sayfutyarova2017AVAS} We retained the first $3N_{\mathrm{Pb}}$ orbitals of the canonicalized AVAS virtual block. The orbital ordering is frozen core, active occupied, active virtual, and remaining virtual. Orthonormality in the atomic-orbital (AO) overlap metric holds to $10^{-8}$. This prescription gives active spaces of 4e/8o, 6e/12o, and 8e/16o for PB2, PB3, and PB4, respectively.

For the frozen-core embedding, only doubly occupied frozen spatial orbitals contribute to the core density.  With $C_{\mathrm{core}}$ denoting their AO-basis coefficient matrix,
\begin{align}
D_{\mathrm{core}} &= 2C_{\mathrm{core}}C_{\mathrm{core}}^{T},\\
V_{\mathrm{core}} &= J[D_{\mathrm{core}}]-\frac{1}{2}K[D_{\mathrm{core}}],\\
h^{\mathrm{eff}} &= C_{\mathrm{act}}^{T}
\left(h^{\mathrm{core}}+V_{\mathrm{core}}\right)C_{\mathrm{act}}.
\end{align}
The frozen-core electronic contribution is
\begin{equation}
E_{\mathrm{core}}^{\mathrm{elec}}
=
\operatorname{Tr}\!\left(D_{\mathrm{core}}h^{\mathrm{core}}\right)
+
\frac{1}{2}
\operatorname{Tr}\!\left(D_{\mathrm{core}}V_{\mathrm{core}}\right),
\end{equation}
and the scalar constant accompanying the active Hamiltonian is
\begin{equation}
E_{\mathrm{const}}=E_{\mathrm{nuc}}+E_{\mathrm{core}}^{\mathrm{elec}}.
\end{equation}
We transformed the density-fitted two-electron integrals to the active spatial-orbital basis. The Hamiltonian uses four-index Coulomb integrals in chemists' notation, without antisymmetrization.

For $N_e$ active electrons in $N_o$ spatial orbitals with $N_\alpha=N_\beta=N_e/2$, the complete fixed-$M_S$ dimension is
\begin{equation}
  D_{\mathrm{CAS}}=\binom{N_o}{N_\alpha}\binom{N_o}{N_\beta}.
\end{equation}
This gives 784, 48,400, and 3,312,400 determinants for PB2--PB4.  The full-CAS singlet ground state was independently recomputed for all three systems, including the one-particle densities used below. The additional $S_1$ singlet root was recomputed for PB2 and PB3; PB4 has no complete-CAS $S_1$ reference in this analysis.  No PB4 excitation-energy error is therefore reported, and roots from a different archived Hamiltonian are not substituted.

\begin{table}[t]
\centering
\caption{Exact roots recomputed from the frozen Hamiltonian caches.}
\label{tab:exact-roots}
\small
\begin{adjustbox}{max width=\textwidth}
\begin{tabular}{lrrrrr}
\toprule
Model & Root & Total energy ($E_h$) & Active electronic ($E_h$) & $\langle S^2\rangle$ & CAS dim. \\
\midrule
PB2 & 0 & -4317.381131012622 & -1.539126912544 & 1.056e-11 & 784 \\
PB2 & 1 & -4317.134234098208 & -1.292229998131 & 4.042e-11 & 784 \\
PB3 & 0 & -6279.878984646396 & -2.743485711752 & 1.162e-11 & 48,400 \\
PB3 & 1 & -6279.628584748699 & -2.493085814055 & 4.098e-11 & 48,400 \\
\bottomrule
\end{tabular}
\end{adjustbox}
\end{table}

We use full-CAS eigenvalues of the reconstructed active-space Hamiltonians as references throughout the source comparisons. The cached PB2 and PB3 $S_0$ values differ from the recomputed values by $3.97\times10^{-10}\,\Eh$ and $4.47\times10^{-10}\,\Eh$, respectively; the PB4 difference is likewise below a nanohartree.  The $S_0$--$S_1$ separations are 0.246896914414 and 0.250399897697 $\Eh$ for PB2 and PB3, or 6.7184 and 6.8137 eV.  They are neutral molecular active-space root gaps.  They are not charged-sector quasiparticle gaps and should not be compared directly with periodic optical or fundamental band gaps.

\subsection{Chemical character and coefficient validation}

The archived Molden files contain the selected occupied and AVAS virtual orbitals and, for comparison, the first $N_{\mathrm{Pb}}$ canonical virtual orbitals. Their spherical-harmonic AO ordering is converted to the PySCF convention before comparison. The complete square canonical coefficient matrix $C$ in each SCF checkpoint satisfies $C^TSC=I$, allowing reconstruction of the overlap metric as $S=C^{-T}C^{-1}$. Stored occupied and comparison canonical orbitals agree with the corresponding checkpoint columns to within $4\times10^{-14}$ in every coefficient; the selected active blocks satisfy $A^TSA=I$ to within $1.1\times10^{-14}$. These checks validate the coefficient ordering and overlap reconstruction independently of the fragment-population result.

For normalized orbital $i$, the Mulliken population of fragment $F$ is
\begin{equation}
w_{Fi}=100\sum_{\mu\in F} A_{\mu i}(SA)_{\mu i}.
\end{equation}
We grouped AOs by fragment: Pb, I, and the C/N/H atoms of the organic cations. Table~\ref{tab:orbital-populations} gives the mean populations of the occupied and AVAS virtual orbitals and the population of the canonical LUMO. These values describe orbital character within the chosen basis.

\begin{table}[htbp]
\centering\small
\caption{Mulliken fragment populations (percent) in the reconstructed active-space orbitals.}
\label{tab:orbital-populations}
\begin{tabular}{llrrrr}
\toprule
Model & Orbital set & Number & Pb & I & C/N/H\\
\midrule
PB2 & Occupied mean & 2 & 22.79 & 76.24 & 0.97 \\
PB2 & AVAS virtual mean & 6 & 83.39 & 16.37 & 0.24 \\
PB2 & Canonical LUMO & 1 & 0.76 & 1.92 & 97.33 \\
PB3 & Occupied mean & 3 & 22.97 & 76.40 & 0.63 \\
PB3 & AVAS virtual mean & 9 & 83.15 & 16.53 & 0.32 \\
PB3 & Canonical LUMO & 1 & 2.30 & 2.12 & 95.58 \\
PB4 & Occupied mean & 4 & 23.07 & 76.09 & 0.84 \\
PB4 & AVAS virtual mean & 12 & 83.23 & 16.42 & 0.36 \\
PB4 & Canonical LUMO & 1 & 18.90 & 4.09 & 77.01 \\
\bottomrule
\end{tabular}
\end{table}

\subsection{Correlated density and configuration weights}

Full-CAS ground states were recomputed from the frozen tensors with PySCF 2.13.1, an energy convergence threshold of $10^{-11}\,\Eh$, and a maximum Davidson subspace of 30 vectors. All solutions converged, reproduce the cached reference energies within $10^{-8}\,\Eh$, and have $\langle S^2\rangle<10^{-6}$. The spin-summed one-particle density matrix $D$ has trace $N_e$. The reference density is $D^{\mathrm{ref}}_{pq}=2\delta_{pq}$ on the first $N_e/2$ spatial orbitals and zero elsewhere.

For fragment $F$, the projected Mulliken operator is
\begin{equation}
 W_F=\tfrac12\left[A^TP_FS A+A^TS P_FA\right],\qquad
 \Delta N_F=\operatorname{Tr}\left[(D-D^{\mathrm{ref}})W_F\right],
\end{equation}
where $A$ is the active AO coefficient matrix, $S$ is the independently evaluated AO overlap, and $P_F$ selects AOs on that fragment. The three fragment changes sum to zero. The frozen-core contribution cancels in this difference. Excitation rank counts electrons in the initially empty active orbitals; its probability is the sum of squared CI coefficients over all determinants of that rank. These observables use the full correlated density, including its off-diagonal entries.

\begin{table}[htbp]
\centering\small
\caption{Ground-state correlation density in the fixed active spaces. All population quantities are in electrons.}
\label{tab:correlation-density}
\begin{adjustbox}{max width=\textwidth}
\begin{tabular}{lrrrrr}
\toprule
Model & Reference weight (\%) & Virtual population & $\Delta N_{\mathrm{Pb}}$ & $\Delta N_{\mathrm{I}}$ & $\Delta N_{\mathrm{C/N/H}}$\\
\midrule
PB2 & 99.19179 & 0.0161956 & +0.0098690 & -0.0097493 & -0.0001197 \\
PB3 & 98.81700 & 0.0237464 & +0.0148278 & -0.0147353 & -0.0000925 \\
PB4 & 98.39866 & 0.0322097 & +0.0202341 & -0.0200542 & -0.0001799 \\
\bottomrule
\end{tabular}
\end{adjustbox}
\end{table}

\subsection{Correlation-energy normalization}

The reference determinant occupies the first $N_e/2$ active spatial orbitals doubly. With $i,j$ restricted to those occupied active orbitals,
\begin{equation}
E_{\mathrm{det}}=E_{\mathrm{const}}+2\sum_i h^{\mathrm{eff}}_{ii}
 +\sum_{ij}\left[2(ii|jj)-(ij|ji)\right].
\end{equation}
The correlation energy within a frozen Hamiltonian is $\Delta E_{\mathrm{corr}}=E_{\mathrm{det}}-E_0^{\mathrm{CAS}}$, and the recovered fraction for selected space $\mathcal S$ is
\begin{equation}
f_{\mathrm{corr}}=1-\frac{E_0^{\mathcal S}-E_0^{\mathrm{CAS}}}{\Delta E_{\mathrm{corr}}}.
\end{equation}
All energies in each ratio use the same Hamiltonian, including its scalar frozen-core constant. The stored pre-reconstruction SCF total energy is not used in this ratio. The normalization does not measure the fraction of all-electron correlation recovered by the active-space model.

\begin{table}[htbp]
\centering\small
\caption{Correlation recovery at the largest discriminating EN-acquisition budget.}
\label{tab:correlation-recovery}
\begin{adjustbox}{max width=\textwidth}
\begin{tabular}{lrrrrr}
\toprule
Model & $E_{\mathrm{det}}$ ($E_h$) & $\Delta E_{\mathrm{corr}}$ ($\mha$) & Selected dim. & Error ($\mha$) & $100f_{\mathrm{corr}}$\\
\midrule
PB2 & -4317.376282045 & 4.848967 & 576 & 0.003670 & 99.9243 \\
PB3 & -6279.871733948 & 7.250698 & 4096 & 0.043943 & 99.3940 \\
PB4 & -7850.021748742 & 9.784454 & 4096 & 0.300159 & 96.9323 \\
\bottomrule
\end{tabular}
\end{adjustbox}
\end{table}

\section{Circuit and hardware-count details}
\label{sec:si-counts}

In the hardware analysis, each measured bit string supplies two equal-length spin strings for determinant selection. Applying the same convention to every run and classical control makes the energy comparison a test of the input distributions at fixed Hamiltonian.

For each cluster, we analyzed ten independent 10,000-shot runs on the 156-qubit \texttt{ibm\_pittsburgh} processor. Gates acted on 18, 27, and 36 physical qubits in PB2, PB3, and PB4. Measurements returned 16, 24, and 32 bits, respectively, one for each logical spin orbital.

IBM Quantum Platform records confirm the executed gate sequences, physical-qubit assignments, and measurement maps for all 30 runs. The corresponding measurement histograms agree exactly with those used in the analysis, covering 300,000 shots.

IBM reported 5~s of processor usage per run, or 50~s per cluster. This quantity excludes queue waiting and is reported separately from the classical timings.

\begin{figure}[p]
\centering
\includegraphics[width=0.94\textwidth,height=0.77\textheight,keepaspectratio]{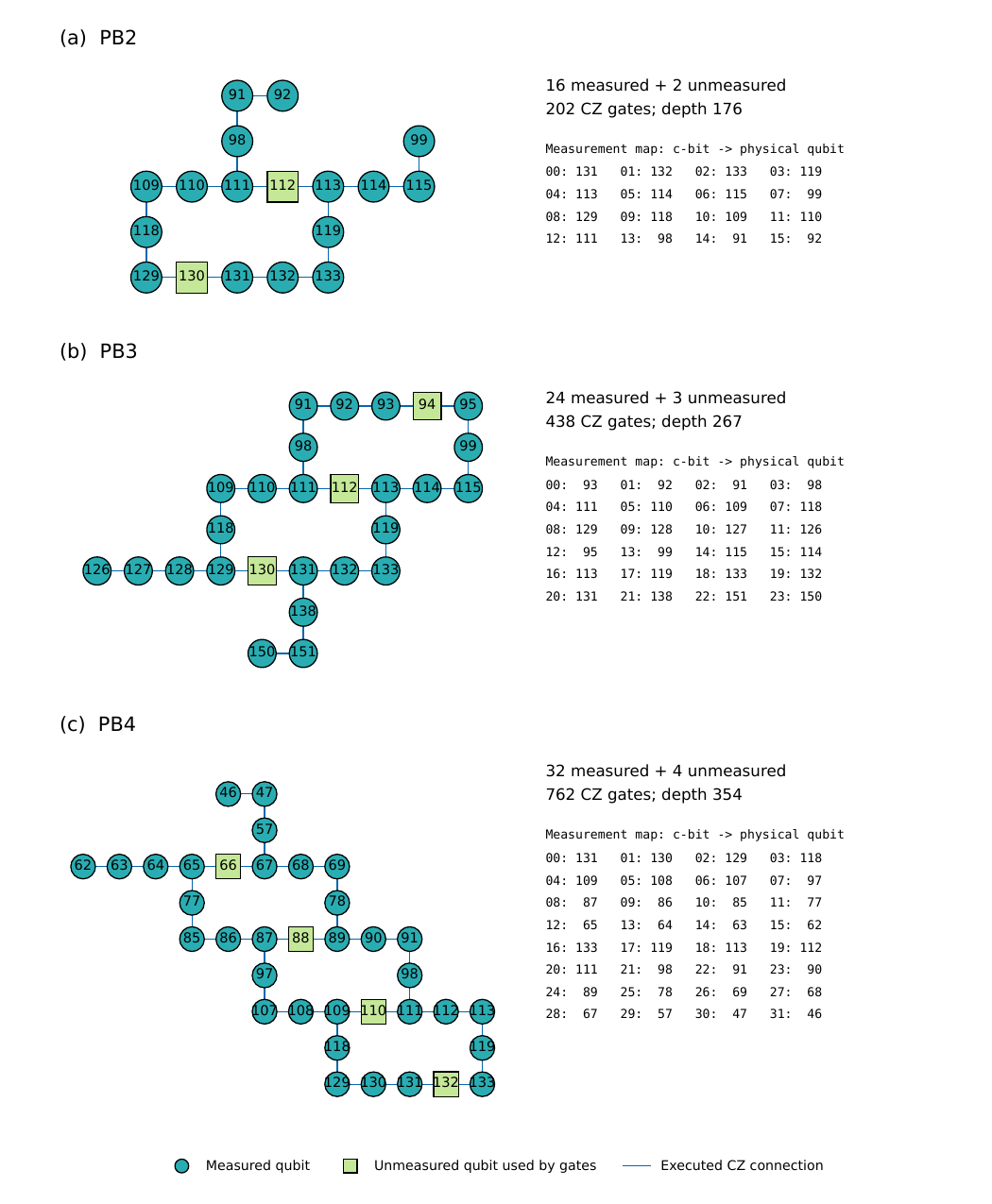}
\caption{Physical qubits used in the IBM measurements. Node labels give physical-qubit indices, and the adjacent lists relate measured qubits to classical output bits. Cyan circles mark measured qubits, pale-green squares mark unmeasured qubits on which gates acted, and blue edges mark CZ gates in the executed circuit. Positions follow the \texttt{ibm\_pittsburgh} topology distributed with Qiskit IBM Runtime 0.47.0.}
\label{fig:si-hardware-layout}
\end{figure}

\begin{table}[t]
\centering
\caption{Transpiled circuit inventory on the 156-qubit \texttt{ibm\_pittsburgh} backend.}
\label{tab:circuits}
\small
\begin{adjustbox}{max width=\textwidth}
\begin{tabular}{lrrrrrr}
\toprule
Model & Measured & Active physical & Depth & Ops. & 2Q & Meas. \\
\midrule
PB2 & 16 & 18 & 176 & 1574 & 202 & 16 \\
PB3 & 24 & 27 & 267 & 3554 & 438 & 24 \\
PB4 & 32 & 36 & 354 & 6320 & 762 & 32 \\
\bottomrule
\end{tabular}
\end{adjustbox}
\end{table}

The operation counts and circuit depths in Table~\ref{tab:circuits} include the final measurements. The gate counts for each cluster are given below.

\begin{itemize}

  \item PB2: 657 $R_z$, 692 $\sqrt{X}$, 7 $X$, 202 CZ, and 16 measurement operations;

  \item PB3: 1514 $R_z$, 1565 $\sqrt{X}$, 13 $X$, 438 CZ, and 24 measurements; and

  \item PB4: 2718 $R_z$, 2791 $\sqrt{X}$, 17 $X$, 762 CZ, and 32 measurements.

\end{itemize}

\begin{table}[t]
\centering
\caption{Hardware sampling diagnostics. TVD is the pairwise distance among the ten postselected run distributions.}
\label{tab:sampling}
\small
\begin{adjustbox}{max width=\textwidth}
\begin{tabular}{lrrrrr}
\toprule
Model & Runs & Shots/run & Survival & Unique physical & TVD \\
\midrule
PB2 & 10 & 10,000 & 0.4814 $\pm$ 0.0077 & 105.6 & 0.0448 $\pm$ 0.0138 \\
PB3 & 10 & 10,000 & 0.2109 $\pm$ 0.0399 & 345.8 & 0.3645 $\pm$ 0.2082 \\
PB4 & 10 & 10,000 & 0.1070 $\pm$ 0.0040 & 489.6 & 0.4678 $\pm$ 0.0242 \\
\bottomrule
\end{tabular}
\end{adjustbox}
\end{table}

\begin{figure}[htbp]

  \centering

  \includegraphics[width=0.98\textwidth]{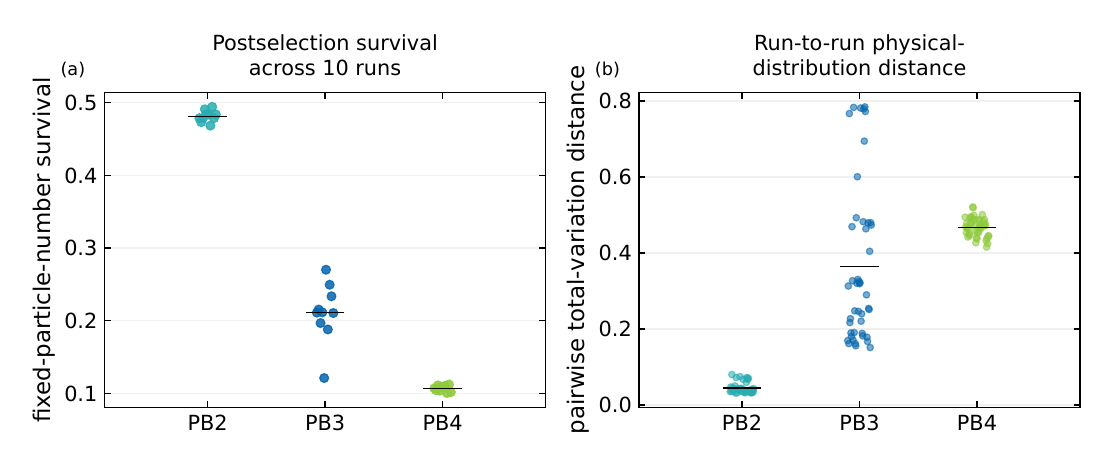}

  \caption{Hardware sampling diagnostics.  Left: fixed-particle-number survival for each of ten hardware runs; horizontal black marks are run means.  Right: all 45 pairwise total-variation distances among the postselected physical distributions for each system.}

  \label{fig:si-sampling}

\end{figure}

The entropy-derived effective support is particularly small relative to the observed support.  The mean $2^H$ values are 1.89, 7.25, and 10.24 for PB2--PB4, whereas the mean numbers of distinct physical determinants are 105.6, 345.8, and 489.6.  A few high-frequency determinants therefore dominate each postselected run.  The pairwise total-variation distributions also show that PB3 contains heterogeneous runs, with distances from 0.151 to 0.784, whereas PB4 is consistently distant across runs (0.416--0.521).  This run structure motivates paired analysis and prohibits treating randomized control replicas derived from one count dictionary as additional independent hardware observations.

\section{Active determinant-acquisition components and the fixed-EN implementation}

The active-acquisition formulation separates the outer selected-space calculation into components that can be replaced independently.  The present AS-SQD calculation fixes one value for every component so that the EN implementation is reproducible and alternative initial determinant sources can be compared without changing the later search.

\begin{table}[t]

\centering

\caption{Component of active determinant acquisition and the concrete choice used in the present proof of concept.}

\label{tab:framework-components}

\small

\begin{tabular}{p{0.25\textwidth}p{0.66\textwidth}}

\toprule

Component & Present implementation \\

\midrule

Initialization & Pool the two postselected spin-sector marginals and retain the highest-weight common spin strings; $B_0=4$ for PB2 and $B_0=8$ for PB3/PB4. \\

Projected solve & Lowest singlet root in the current Cartesian-product determinant space, with a final $0.2\,\Eh$ spin penalty. \\

Candidate generation & Generate Hamiltonian-connected external determinants from at most 80 current determinants with the largest amplitudes. \\

Acquisition function & Magnitude of the ground-state EN second-order contribution, with a $10^{-8}\,\Eh$ denominator floor. \\

Aggregation and update & Sum determinant scores onto their constituent spin strings and add the highest-ranked absent strings until the next requested budget. \\

Stopping and output & Stop at each declared $B$ and diagonalize the exactly $B^2$-dimensional selected-CI space. \\

\bottomrule

\end{tabular}

\end{table}

Only the acquisition row uses the EN formula.  A state-averaged perturbative score, a heat-bath or first-order-amplitude criterion, a measurement-aware score, or a learned classifier/ranker can replace that row, with any required change to candidate generation declared separately.  The source comparisons keep the EN score fixed. Section~\ref{sec:sci} describes a separate heat-bath benchmark.

\subsection{Components held unchanged in the source comparison}

For every initial determinant source:

\begin{itemize}

  \item the same frozen Hamiltonian is used;

  \item the initial spin-string count is 4 for PB2 and 8 for PB3/PB4;

  \item the same requested budgets are evaluated;

  \item the same maximum of 80 dominant determinants is used to generate Hamiltonian-connected candidates;

  \item the EN denominator floor is $10^{-8}\,\Eh$;

  \item the final spin penalty is $0.2\,\Eh$;

  \item one active-search cycle is executed per successive budget increment; and

  \item the final determinant dimension is exactly $B^2$.

\end{itemize}

The ``none'' arm selects the requested number of spin strings from the source ranking without Hamiltonian-guided expansion.  The ``ground\_en'' arm starts from the same initial size and adds strings using the ground-state EN score before each larger budget is evaluated.  PB2 therefore uses zero through six active cycles across its seven budgets; PB3 and PB4 use zero through five cycles.

\subsection{Initial determinant sources and the count features they retain}

\begin{table}[t]

\centering

\caption{Initial-source construction map.  ``Measured support'' and ``measured frequency'' refer to physical, postselected hardware determinants.}

\label{tab:seed-map}

\small

\begin{tabular}{lcccc}

\toprule

Initial source & QPU data & Support & Frequency assignment & Joint pairing used \\

\midrule

Quantum frequency & yes & measured & measured & no \\

Support uniform & yes & measured & uniform & no \\

Frequency shuffle & yes & measured & permuted multiset & no \\

Marginal product & yes & reconstructed & marginal product & no \\

Uniform physical & no & uniform sector & uniform samples & no \\

Classical diagonal & no & $H_{AA}$ ranked & deterministic rank & no \\

\bottomrule

\end{tabular}

\end{table}

The last column is ``no'' for every AS-SQD initial source because initialization pools one-spin marginals before selecting a common spin-string set.  For this exact initializer, the joint quantum-frequency distribution and the independent product of its $\alpha$ and $\beta$ marginals yield the same pooled weights.  Their identical energies at every run and budget are an implementation invariant.  Pair correlation is tested only in the standard-SQD experiment.

\begin{table}[p]
\centering
\caption{Quantum-frequency initialization versus alternative initial sources under the same ground-state EN acquisition loop.}
\label{tab:as-seed-evidence}
\scriptsize
\begin{adjustbox}{max width=\textwidth}
\begin{tabular}{llrrrr}
\toprule
Model & Alternative source & Budgets & Quantum & Alternative & Unresolved \\
\midrule
PB2 & Classical diagonal & 7 & 0 & 0 & 7 \\
PB2 & Frequency shuffle & 7 & 6 & 0 & 1 \\
PB2 & Marginal product & 7 & 0 & 0 & 7 \\
PB2 & Support uniform & 7 & 1 & 0 & 6 \\
PB2 & Uniform physical & 7 & 6 & 0 & 1 \\
PB3 & Classical diagonal & 6 & 1 & 1 & 4 \\
PB3 & Frequency shuffle & 6 & 6 & 0 & 0 \\
PB3 & Marginal product & 6 & 0 & 0 & 6 \\
PB3 & Support uniform & 6 & 0 & 0 & 6 \\
PB3 & Uniform physical & 6 & 6 & 0 & 0 \\
PB4 & Classical diagonal & 6 & 3 & 0 & 3 \\
PB4 & Frequency shuffle & 6 & 6 & 0 & 0 \\
PB4 & Marginal product & 6 & 0 & 0 & 6 \\
PB4 & Support uniform & 6 & 1 & 0 & 5 \\
PB4 & Uniform physical & 6 & 6 & 0 & 0 \\
\bottomrule
\end{tabular}
\end{adjustbox}
\end{table}

The directional table uses the quantum-frequency initial source as primary.  It should not be read as a multiple-testing-adjusted discovery table.  For example, PB4 shows three quantum-favored and three unresolved budgets against the classical diagonal source under EN expansion, but all resolved benefits occur before $B=48$ and the two largest budgets are exact ties.  Persistence with budget is therefore a stronger criterion than merely counting favored cells.

\section{Changes to measured count features before standard-SQD recovery}

\subsection{Common recovery settings}

Every standard-SQD control uses qiskit-addon-sqd configuration recovery with 100 samples per batch, five batches, ten maximum iterations, an energy tolerance of $10^{-5}$, an occupancy tolerance of $10^{-5}$, and a carryover threshold of $10^{-4}$.  A final $0.2\,\Eh$ spin shift targets the singlet roots.  All standard-SQD jobs report exact dimension matching.  The final selected-CI space is not the number of distinct measured bit strings; it is the Cartesian product of the selected $\alpha$ and $\beta$ string sets.

\subsection{Count dictionaries supplied to the unchanged recovery calculation}

\begin{table}[t]

\centering

\caption{Standard-SQD input controls and the measured count features they preserve.}

\label{tab:standard-map}

\small

\begin{tabular}{lccccc}

\toprule

Input & QPU & Raw support & Count multiset & Half marginals & Pairing \\

\midrule

Quantum raw & yes & yes & yes & yes & yes \\

Physical only & yes & physical subset & rescaled & no$^a$ & yes$^b$ \\

Support uniform & yes & yes & no & no & support only \\

Frequency shuffle & yes & yes & yes & no & altered \\

Half permutation & yes & no & no & exactly & destroyed \\

Uniform physical & no & no & no & no & no \\

Classical diagonal & no & no & no & no & no \\

\bottomrule

\multicolumn{6}{l}{\footnotesize $^a$The physical-only rescaling is not constrained to preserve raw half marginals exactly.}\\

\multicolumn{6}{l}{\footnotesize $^b$Pairing among retained physical strings is inherited before recovery.}\\

\end{tabular}

\end{table}

The half-permutation control changes joint correlation directly: the empirical $\alpha$ list and empirical $\beta$ list are independently unchanged, but their shotwise association is randomized.  Frequency shuffling changes a different feature: it preserves the observed support and the entire count multiset but alters which bit string receives each count.  Support uniform retains only the fact that a string was observed.  Because configuration recovery is nonlinear, each modified count dictionary must be run through the full pipeline.

\begin{table}[p]
\centering
\caption{Complete standard-SQD directional classification from paired 95\% bootstrap intervals.}
\label{tab:standard-all-evidence}
\scriptsize
\begin{adjustbox}{max width=\textwidth}
\begin{tabular}{llrrrr}
\toprule
Model & Comparator & Budgets & Quantum & Control & Unresolved \\
\midrule
PB2 & Classical diagonal + EN & 7 & 0 & 5 & 2 \\
PB2 & Classical diagonal SQD & 7 & 0 & 6 & 1 \\
PB2 & Frequency shuffle & 7 & 1 & 0 & 6 \\
PB2 & Half re-pairing & 7 & 0 & 0 & 7 \\
PB2 & Physical-only quantum counts & 7 & 0 & 0 & 7 \\
PB2 & Uniform weights on measured support & 7 & 0 & 0 & 7 \\
PB2 & Uniform physical & 7 & 6 & 0 & 1 \\
PB2 & AS-SQD quantum + EN & 7 & 0 & 5 & 2 \\
PB3 & Classical diagonal + EN & 6 & 1 & 5 & 0 \\
PB3 & Classical diagonal SQD & 6 & 0 & 4 & 2 \\
PB3 & Frequency shuffle & 6 & 2 & 0 & 4 \\
PB3 & Half re-pairing & 6 & 0 & 0 & 6 \\
PB3 & Physical-only quantum counts & 6 & 0 & 0 & 6 \\
PB3 & Uniform weights on measured support & 6 & 1 & 0 & 5 \\
PB3 & Uniform physical & 6 & 6 & 0 & 0 \\
PB3 & AS-SQD quantum + EN & 6 & 1 & 5 & 0 \\
PB4 & Classical diagonal + EN & 6 & 1 & 5 & 0 \\
PB4 & Classical diagonal SQD & 6 & 0 & 5 & 1 \\
PB4 & Frequency shuffle & 6 & 0 & 0 & 6 \\
PB4 & Half re-pairing & 6 & 0 & 0 & 6 \\
PB4 & Physical-only quantum counts & 6 & 1 & 0 & 5 \\
PB4 & Uniform weights on measured support & 6 & 0 & 0 & 6 \\
PB4 & Uniform physical & 6 & 6 & 0 & 0 \\
PB4 & AS-SQD quantum + EN & 6 & 0 & 5 & 1 \\
\bottomrule
\end{tabular}
\end{adjustbox}
\end{table}

The complete table confirms three distinct outcomes.  First, quantum raw is consistently favored against uniform physical sampling except at the PB2 full-CAS tie.  Second, no paired interval favors quantum raw over half re-pairing.  Third, Hamiltonian-informed controls are favored much more often than quantum raw.  The physical-only control has one quantum-raw-favored PB4 budget and otherwise unresolved intervals, indicating that unphysical raw strings are not a simple monotonic benefit or penalty after recovery.

\begin{figure}[htbp]

  \centering

  \includegraphics[width=0.98\textwidth]{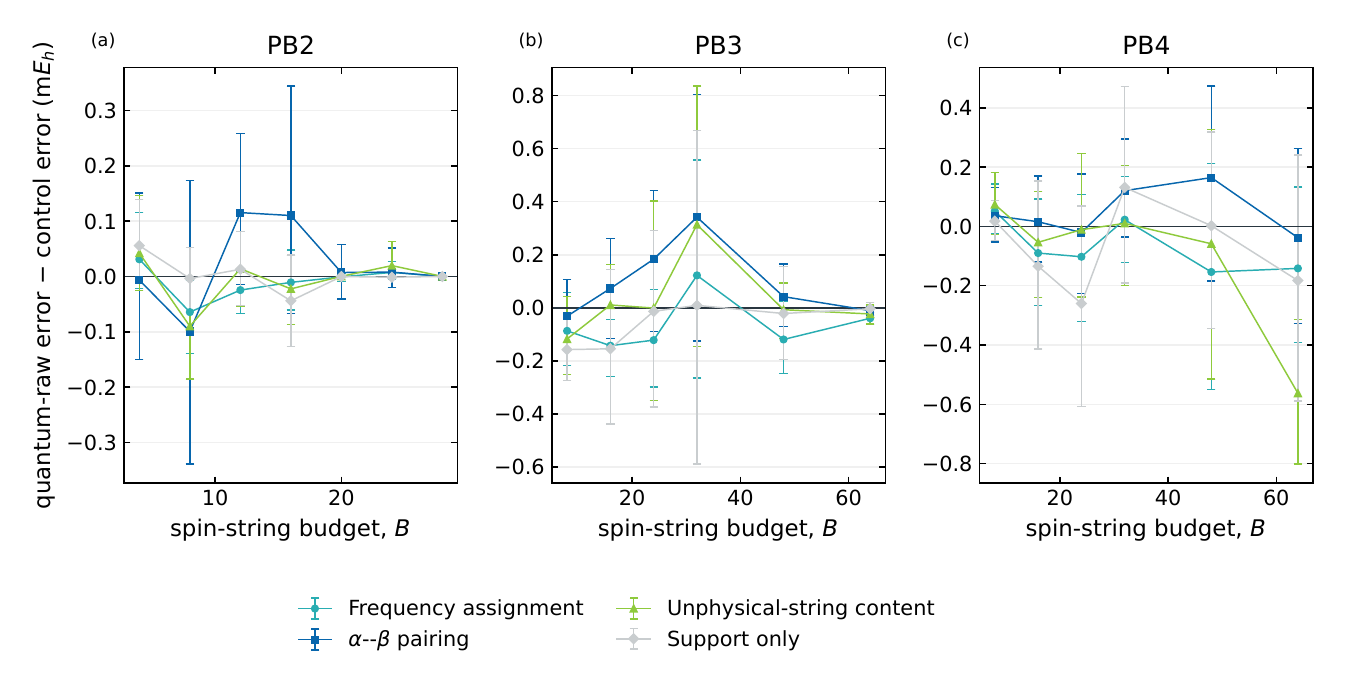}

  \caption{Energy changes produced by modifying measured count features before standard-SQD recovery.  Each value is raw-quantum error minus control error, so negative values favor the unmodified quantum counts.  Error bars are paired 95\% bootstrap intervals over hardware runs.  The effects remain close to zero relative to the quantum-versus-uniform contrast and do not show a common trend across systems.}

  \label{fig:si-information}

\end{figure}

\section{Chemical-accuracy threshold as a descriptive compression metric}

The $1.6\,\mha$ threshold summarizes convergence to the exact active-space ground-state energy. Basis-set, active-space, geometry, relativistic, and finite-cluster errors lie outside this comparison. We determined threshold crossings from the run-level mean. We also determined the fraction of individual hardware runs that met the threshold.

\begin{table}[t]
\centering
\caption{First budget at which the run-level mean ground-state error is at most 1.6 m$E_h$. A dash means that the threshold is not reached in the tested range.}
\label{tab:first-chemical}
\small
\begin{adjustbox}{max width=\textwidth}
\begin{tabular}{llrrr}
\toprule
Model & Method & $B$ & $B^2$ & CAS fraction \\
\midrule
PB2 & AS-SQD, quantum-frequency init. & 8 & 64 & 8.16\% \\
PB2 & AS-SQD, classical-diagonal init. & 8 & 64 & 8.16\% \\
PB2 & Std. SQD, raw quantum counts & 8 & 64 & 8.16\% \\
PB2 & Std. SQD, classical-diagonal counts & 8 & 64 & 8.16\% \\
PB3 & AS-SQD, quantum-frequency init. & 24 & 576 & 1.19\% \\
PB3 & AS-SQD, classical-diagonal init. & 24 & 576 & 1.19\% \\
PB3 & Std. SQD, raw quantum counts & 48 & 2,304 & 4.76\% \\
PB3 & Std. SQD, classical-diagonal counts & 24 & 576 & 1.19\% \\
PB4 & AS-SQD, quantum-frequency init. & 48 & 2,304 & 0.0696\% \\
PB4 & AS-SQD, classical-diagonal init. & 48 & 2,304 & 0.0696\% \\
PB4 & Std. SQD, raw quantum counts & -- & -- & -- \\
PB4 & Std. SQD, classical-diagonal counts & 64 & 4,096 & 0.124\% \\
\bottomrule
\end{tabular}
\end{adjustbox}
\end{table}

PB4 is the most discriminating case.  Both EN active-search inputs cross the threshold at $B=48$ (2304 determinants, 0.0696\% of full CAS).  Classical-diagonal standard SQD crosses at $B=64$, with nine of ten runs successful.  Raw-quantum standard SQD does not cross in the tested range.  This is an accuracy-versus-selected-dimension statement; it is not an end-to-end speedup because circuit time and classical candidate-scoring cost are not placed on a common hardware-normalized clock.

\section{Empirical runtime decomposition}

For standard SQD we measured the time spent in configuration recovery and final-root evaluation, the total elapsed time, and peak resident memory. For active acquisition we recorded the cumulative time spent solving the projected problem before expansion and generating and ranking candidates, the final solve time at each budget, total elapsed time, candidate counts, and peak resident memory. For stochastic inputs, we first averaged replicates within each hardware run and then calculated the mean and sample standard deviation across runs.

\begin{table}[htbp]
\centering
\caption{Empirical classical wall-time decomposition at the largest discriminating budget. Values are run-level mean $\pm$ sample standard deviation for the total and component means in seconds. Provider queue and QPU execution times are not included.}
\label{tab:runtime}
\scriptsize
\begin{adjustbox}{max width=\textwidth}
\begin{tabular}{llrrrrrr}
\toprule
Model & Pipeline/input & $B$ & Total & Recovery & Pre-solves & EN scoring & Final diag. \\
\midrule
PB2 & Standard SQD, quantum raw & 24 & 0.87 $\pm$ 0.18 & 0.54 & 0.00 & 0.00 & 0.32 \\
PB2 & Standard SQD, classical diagonal & 24 & 0.49 $\pm$ 0.03 & 0.19 & 0.00 & 0.00 & 0.29 \\
PB2 & EN acquisition, quantum init. & 24 & 2.00 $\pm$ 0.46 & 0.00 & 0.81 & 0.17 & 0.20 \\
PB2 & EN acquisition, classical init. & 24 & 1.75 $\pm$ 0.08 & 0.00 & 0.70 & 0.14 & 0.20 \\
PB3 & Standard SQD, quantum raw & 64 & 4.88 $\pm$ 0.86 & 3.70 & 0.00 & 0.00 & 1.17 \\
PB3 & Standard SQD, classical diagonal & 64 & 2.58 $\pm$ 0.14 & 1.44 & 0.00 & 0.00 & 1.13 \\
PB3 & EN acquisition, quantum init. & 64 & 7.42 $\pm$ 0.77 & 0.00 & 2.39 & 1.77 & 0.94 \\
PB3 & EN acquisition, classical init. & 64 & 6.77 $\pm$ 0.96 & 0.00 & 2.15 & 1.54 & 0.90 \\
PB4 & Standard SQD, quantum raw & 64 & 14.91 $\pm$ 2.16 & 11.47 & 0.00 & 0.00 & 3.42 \\
PB4 & Standard SQD, classical diagonal & 64 & 11.27 $\pm$ 0.45 & 6.47 & 0.00 & 0.00 & 4.79 \\
PB4 & EN acquisition, quantum init. & 64 & 27.49 $\pm$ 0.96 & 0.00 & 6.47 & 10.04 & 4.35 \\
PB4 & EN acquisition, classical init. & 64 & 29.81 $\pm$ 0.39 & 0.00 & 7.69 & 9.55 & 4.79 \\
\bottomrule
\end{tabular}
\end{adjustbox}
\end{table}

For PB4 at $B=64$, candidate generation and ranking took 10.04 of 27.49~s when EN acquisition started from quantum frequencies and 9.55 of 29.81~s when it started from classical diagonal ranking. In standard SQD, configuration recovery took 11.47 of 14.91~s with raw quantum counts and 6.47 of 11.27~s with the classical diagonal input. These timings characterize the measured classical implementations. The 50~s of processor usage per cluster reported by IBM is a separate measure and does not establish end-to-end latency.

\section{Neutral active-space root separations}

\begin{figure}[htbp]

  \centering

  \includegraphics[width=0.98\textwidth]{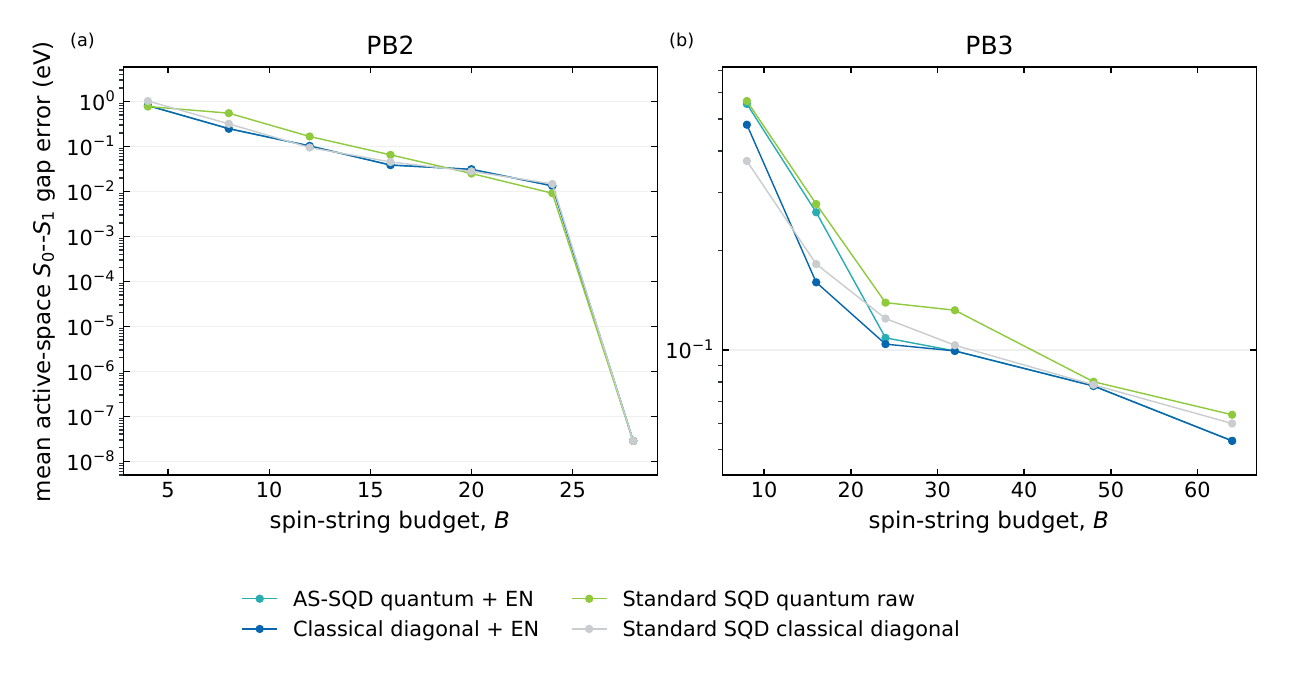}

  \caption{Absolute error in the neutral active-space $S_0$--$S_1$ root separation for PB2 and PB3.  PB4 is omitted because no exact full-CAS $S_1$ reference was saved.  The EN active-search rule is ground-state-specific, so these data are secondary rather than a state-balanced excited-state benchmark. Errors below $10^{-8}$ eV are plotted at $10^{-8}$ eV.}

  \label{fig:si-gaps}

\end{figure}

At PB3 and $B=64$, the mean gap errors are 0.053169 eV for quantum-frequency + EN, 0.053169 eV for classical-diagonal + EN, 0.059998 eV for classical-diagonal standard SQD, and 0.063780 eV for raw-quantum standard SQD.  At PB2, all methods become exact at $B=28$ because the selected product space is the complete CAS.  The absence of a PB4 exact root and the ground-state acquisition rule prevent a quantitative state-averaged conclusion.  Extended SQD or explicitly state-averaged determinant scoring would be more appropriate for such a claim.\cite{Barison2025ExcitedSQD}

\section{Independent validation with recorded orbital and circuit correspondence}
\label{sec:matched-validation}

The ideal-sampling validation constructs each circuit from the active-orbital coefficients of the corresponding frozen Hamiltonian. Calculations use Python 3.12.15, PySCF 2.13.1, ffsim 0.0.80, Qiskit 2.4.2, and qiskit-addon-sqd 0.12.1.\cite{Sun2018PySCF,ffsim2026,QiskitAddonSQD2026}

\subsection{AO reconstruction and explicit qubit convention}

For each system, the occupied core coefficients are read from the saved SCF checkpoint and the active coefficients are read from its archived Molden export, with spherical AO ordering converted to the PySCF convention. The overlap matrix is evaluated directly from the AO basis. Active orthonormality, core--active orthogonality, and equality of the active occupied block to the selected canonical occupied columns are checked to $10^{-8}$. Recalculation of the density-fitted frozen-core one-electron integrals, two-electron integrals, and scalar constant reproduces each cache to below $10^{-7}\,\Eh$ in the maximum absolute component error. These calculations do not reoptimize the geometry or rerun SCF.

With $n_o$ active spatial orbitals, logical qubit $q_p$ represents the alpha spin orbital $p$, and $q_{n_o+p}$ represents its beta counterpart, for $0\leq p<n_o$. Measurement maps $q_k$ to classical bit $c_k$, with $c_0$ at the rightmost position in a measured bit string. Active occupied orbitals precede the selected AVAS virtual orbitals. For each ideal circuit, we recorded the molecular orbitals and state-preparation parameters used to generate it.

\subsection{Fixed-basis state construction and validation}

An active-only restricted reference is defined with identity MO coefficients and the first $N_{\mathrm{Pb}}$ spatial orbitals doubly occupied. CCSD is solved in this fixed, generally noncanonical basis with energy convergence tolerance $10^{-10}\,\Eh$ and amplitude-norm tolerance $10^{-8}$, retaining the off-diagonal Fock terms. No SCF orbital rotation or variational orbital optimization is applied. The converged $t_1$ and $t_2$ amplitudes initialize one spin-balanced LUCJ layer using ffsim, with same-spin nearest-neighbor pairs $(p,p+1)$ and opposite-spin onsite pairs $(p,p)$. The truncated amplitude-factorization fit allows up to 1000 iterations; it is not a variational energy optimization. Because a repeated nonlinear fit can produce different parameters, the exact parameter tensors used here are archived and reused for reproduction.

The circuits are decomposed into $R_z$, $\sqrt X$, $X$, and CX gates before serialization. Particle-number-sector statevectors are normalized and their electronic energies contracted with the same cached integrals; the large frozen-core scalar is added after contraction. An independent PySCF contraction agrees to below $10^{-9}\,\Eh$ for all three systems. PB2 is additionally checked against the full native-gate Qiskit statevector, with fidelity $0.999999999999995$. The remaining ideal energies and logical circuit sizes are listed in Table~\ref{tab:matched-circuits}; these depths precede hardware routing and exclude measurement.

\begin{table}[htbp]
\centering
\caption{New orbital-linked ideal circuits and EN validation. Variational error is measured against the full-CAS ground state. The final EN errors are identical for the ideal-count and deterministic diagonal sources at the displayed precision.}
\label{tab:matched-circuits}
\small
\begin{adjustbox}{max width=\textwidth}
\begin{tabular}{lrrrrrr}
\toprule
Model & Qubits & Depth & CX & Variational error ($\mha$) & Final $B$ & EN error ($\mha$) \\
\midrule
PB2 & 16 & 229 & 352 & 4.359909 & 28 & $<10^{-6}$ \\
PB3 & 24 & 337 & 800 & 0.926534 & 64 & 0.045793 \\
PB4 & 32 & 445 & 1420 & 4.054599 & 64 & 0.300147 \\
\bottomrule
\end{tabular}
\end{adjustbox}
\end{table}

\subsection{Controlled ideal-count source comparison}

Ten independent multinomial samples of 10,000 shots are drawn from each saved ideal state. For PB$n$ and zero-based replicate $r$, the sampling seed is $680000+100n+r$. These are ideal simulation samples, not hardware observations. The initial ideal-count space consists of the four most frequent pooled spin strings, including the reference string. The deterministic comparator selects four strings by increasing diagonal energy $H_{(s,s),(s,s)}$, with integer-order tie breaking. Both sources therefore begin with a 16-determinant Cartesian-product space. The artificial equal counts used to encode the deterministic initializer only specify its support; they are not measurements or ten stochastic replicates.

Both sources use the same ground-state EN acquisition routine, at most 500 dominant determinants with squared CI coefficients greater than $10^{-6}$, and one projected root. A $0.2\,\Eh$ spin penalty targets the singlet sector; reported energies are the unshifted Hamiltonian expectation values, with the penalty contribution removed. The spin-string budgets are $(4,8,16,24,28)$ for PB2 and $(4,8,16,32,48,64)$ for PB3 and PB4. Absent strings receive their maximum constituent EN score (denominator floor $10^{-6}\,\Eh$). This separate protocol is not pooled with the archived hardware comparison, which uses at most 80 parents, sums scores per string, and applies a denominator floor of $10^{-8}\,\Eh$. We recorded counts for each run and energies at each budget.

\begin{figure}[htbp]
\centering
\includegraphics[width=\textwidth]{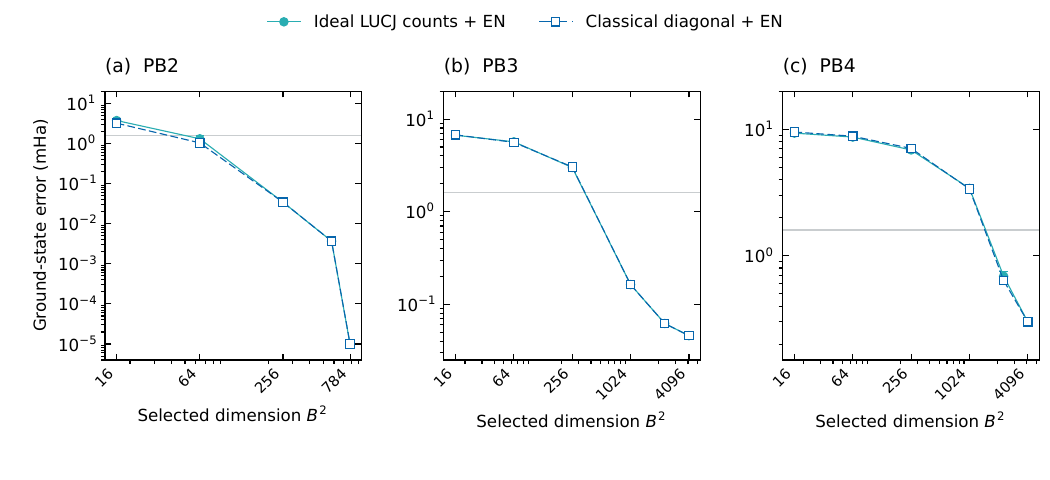}
\caption{EN acquisition from the new orbital-linked ideal LUCJ counts and the deterministic diagonal initializer. Cyan points are means of ten independent ideal 10,000-shot samples; error bars are sample standard deviations. Blue open squares denote the single deterministic classical calculation. Each source starts with four spin strings and follows the same subsequent EN procedure. The horizontal gray line is $1.6\,\mha$. The panels use different vertical ranges; PB2 errors below $10^{-5}\,\mha$ are displayed at that floor. These data are independent of the archived hardware runs.}
\label{fig:si-matched-validation}
\end{figure}

Both initial sources reach the same final ground-state error, with differences at smaller budgets of mixed sign (Figure~\ref{fig:si-matched-validation}). Thus the recorded molecular-basis experiment reproduces the central observation that the tested EN procedure can remove initial-source accuracy differences at the final selected-space budget.

\subsection{Density accuracy after EN selection}

The selected-CI vectors are embedded in the complete spin-string basis, with zeros outside the selected product space. Independent full-space contraction reproduces the reported unshifted selected-CI energies to below $10^{-8}\,\Eh$. The spin-summed one-particle densities are evaluated from these embedded vectors and compared with the independently converged full-CAS density using the same AO fragment projectors. The final deterministic EN space and the first ideal-count replicate give the same final values at the displayed precision; the latter is a single representative replicate, not a density uncertainty estimate over ten samples.

\begin{table}[htbp]
\centering
\caption{Recovery of the correlation-induced Pb Mulliken population change by the new EN-selected spaces. $\Delta N_{\mathrm{Pb}}$ is relative to the fixed doubly occupied reference; population entries are in electrons. The final two columns quantify density and spin errors independently of the energy criterion.}
\label{tab:matched-density}
\small
\begin{adjustbox}{max width=\textwidth}
\begin{tabular}{lrrrrrr}
\toprule
Model & $B$ & Full-CAS $\Delta N_{\mathrm{Pb}}$ & EN $\Delta N_{\mathrm{Pb}}$ & Absolute error & $\|D_{\mathrm{EN}}-D_{\mathrm{CAS}}\|_F$ & $\langle S^2\rangle$ \\
\midrule
PB2 & 28 & 0.009868984 & 0.009868956 & $2.83\times10^{-8}$ & $1.94\times10^{-6}$ & $3.67\times10^{-12}$ \\
PB3 & 64 & 0.014827825 & 0.014602814 & $2.25\times10^{-4}$ & $4.04\times10^{-4}$ & $1.02\times10^{-5}$ \\
PB4 & 64 & 0.020234087 & 0.018635558 & $1.60\times10^{-3}$ & $2.78\times10^{-3}$ & $1.06\times10^{-4}$ \\
\bottomrule
\end{tabular}
\end{adjustbox}
\end{table}

The selected product spaces are singlet-targeted but not exactly spin adapted, as reflected by the small finite $\langle S^2\rangle$ values. The PB4 final space retains 92.1\% of the full-CAS Pb population change. This percentage is specific to the stated Mulliken partition and does not imply equivalent accuracy for other observables. We evaluated the densities of the initial four-string and final spaces for both sources.

\section{Statistical conventions and interpretation}
\label{sec:si-statistics}

For stochastic count transformations and QPU-free sampling controls, ten replicas are generated inside each hardware run.  The hierarchy is therefore

\begin{equation}
  \text{system}\ \supset\ \text{hardware run}\ \supset\ \text{control replicate}\ \supset\ \text{budget}.
\end{equation}

Control replicas are averaged within a hardware run before computing a paired difference.  The sample size is ten, not one hundred.  The same rule applies to standard-SQD randomized inputs.  Bootstrap confidence intervals resample the ten paired runs with replacement 10,000 times.

The paired effect is primary quantum error minus comparison error.  The signs are:

\begin{align}
  \Delta<0 &: \text{quantum input has lower error},\\
  \Delta>0 &: \text{comparison input has lower error}.
\end{align}

We calculated unadjusted paired $t$ and Wilcoxon test results and applied the Holm correction within each planned comparison family.  No Holm-adjusted Wilcoxon value is below 0.05; the minimum adjusted values are 0.296875 for standard SQD and 0.37109375 for the initial-source comparison.  This follows from the coarse attainable signed-rank probabilities at $n=10$ and the number of tests.  Several Holm-adjusted paired $t$ tests are below 0.05, especially for large systematic classical advantages.  We report paired effect sizes and intervals alongside both tests.

The budget-level directional count treats an effect as quantum-favored only when the entire bootstrap interval is less than $-10^{-6}\,\mha$ and comparison-favored only when it is greater than $+10^{-6}\,\mha$.  This tolerance corrects a purely numerical artifact at PB2 $B=28$, where all methods use the full CAS but some floating-point differences are on the order of $10^{-25}\,\mha$.

\clearpage

\section{Fixed-count selected CI and product-space fidelity}
\label{sec:sci}

\subsection{Variational calculations}

We implemented determinant-level CIPSI and the variational stage of SHCI (HCI) for direct comparisons at specified dimensions.\cite{Huron1973CIPSI,Garniron2019QP2,Holmes2016HCI,Sharma2017SHCI} The calculations use the frozen integrals and the $M_S=0$ sector. From the doubly occupied reference we grow nested spaces through $M=4$ and 16, then follow the dimensions in Table~\ref{tab:all-ci}. Each update enumerates all single and double substitutions of all parents in the current variational state. For an external determinant $A$, define $t_{AI}=H_{AI}c_I$ and $u_A=\sum_I t_{AI}$. The two rankings are
\begin{equation}
  s_A^{\rm CIPSI}=|u_A|^2/(H_{AA}-E),\qquad
  s_A^{\rm HCI}=\max_I |t_{AI}|.
\end{equation}
All external denominators were positive. We retain the highest scores needed to reach the next dimension in one update. This fixes the heat-bath cutoff by rank at each step. Exact ties at the boundary are resolved by ascending determinant address (increasing $\alpha$ bit pattern followed by increasing $\beta$ bit pattern). These fixed-count implementations differ from threshold-converged production calculations. For the product control, each EN score contributes once to each constituent spin string, including both contributions for a repeated string. The highest-ranked absent strings are added to a common pool of size $B$ before forming all $B^2$ pairs.

We diagonalize the unshifted projected Hamiltonian for all three controls, with no spin completion or spin penalty. At fixed dimension, a tied pair of spin-interchanged determinants can be split. Across all 57 states, $\langle S^2\rangle$ was below 0.00402. After embedding the coefficients into the full CAS, independent PySCF contraction gave projected residual norms below $3\times10^{-13}\,\Eh$ and reproduced all variational energies within $10^{-9}\,\Eh$. The full-CAS density protocol in Section~\ref{sec:matched-validation} also supplies the Pb population operator. We evaluated spin diagnostics, energy residuals, and population changes for each state.

\begin{table}[htbp]
\centering
\caption{Variational errors in $\mha$ from the common reference and full parent set. $L_B$ is the lower bound on product infidelity. $I_{\rm C}$ and $I_{\rm H}$ denote $1-|\langle\Psi_{\rm CAS}|\Phi\rangle|^2$ for the CIPSI and HCI variational states. At the PB2 full-CAS endpoint we report errors below $10^{-6}\,\mha$ and infidelities below $10^{-10}$ as zero.}
\label{tab:all-ci}
\small
\begin{adjustbox}{max width=\textwidth}
\begin{tabular}{lrrrrrrr}
\toprule
Model & $M$ & Product EN & CIPSI & HCI & $L_B$ & $I_{\rm C}$ & $I_{\rm H}$ \\
\midrule
PB2 & 16 & 2.8962 & 1.1009 & 1.0946 & $4.42\times10^{-3}$ & $1.83\times10^{-3}$ & $1.78\times10^{-3}$ \\
PB2 & 64 & 0.9967 & 0.3722 & 0.3137 & $9.26\times10^{-4}$ & $6.21\times10^{-4}$ & $5.26\times10^{-4}$ \\
PB2 & 144 & 0.2224 & 0.0156 & 0.0198 & $1.86\times10^{-4}$ & $2.28\times10^{-5}$ & $2.36\times10^{-5}$ \\
PB2 & 256 & 0.0310 & 0.0013 & 0.0028 & $2.61\times10^{-5}$ & $1.53\times10^{-6}$ & $2.56\times10^{-6}$ \\
PB2 & 400 & 0.0125 & $1.68\times10^{-4}$ & $8.28\times10^{-4}$ & $9.24\times10^{-6}$ & $1.81\times10^{-7}$ & $8.44\times10^{-7}$ \\
PB2 & 576 & 0.0035 & $1.48\times10^{-5}$ & $3.26\times10^{-4}$ & $2.06\times10^{-6}$ & $1.59\times10^{-8}$ & $2.98\times10^{-7}$ \\
PB2 & 784 & 0 & 0 & 0 & 0 & 0 & 0 \\
PB3 & 64 & 5.3640 & 1.5817 & 1.4987 & $6.88\times10^{-3}$ & $2.41\times10^{-3}$ & $2.34\times10^{-3}$ \\
PB3 & 256 & 2.6918 & 0.2017 & 0.1937 & $2.54\times10^{-3}$ & $2.80\times10^{-4}$ & $2.71\times10^{-4}$ \\
PB3 & 576 & 0.6245 & 0.0604 & 0.0733 & $5.23\times10^{-4}$ & $6.62\times10^{-5}$ & $7.80\times10^{-5}$ \\
PB3 & 1024 & 0.1286 & 0.0209 & 0.0364 & $1.05\times10^{-4}$ & $1.96\times10^{-5}$ & $3.14\times10^{-5}$ \\
PB3 & 2304 & 0.0593 & 0.0047 & 0.0099 & $4.51\times10^{-5}$ & $4.03\times10^{-6}$ & $8.36\times10^{-6}$ \\
PB3 & 4096 & 0.0409 & 0.0016 & 0.0045 & $2.80\times10^{-5}$ & $1.32\times10^{-6}$ & $3.87\times10^{-6}$ \\
PB4 & 64 & 8.6928 & 5.4827 & 5.5321 & $1.16\times10^{-2}$ & $8.73\times10^{-3}$ & $8.78\times10^{-3}$ \\
PB4 & 256 & 6.7396 & 2.3287 & 2.3324 & $7.98\times10^{-3}$ & $3.64\times10^{-3}$ & $3.62\times10^{-3}$ \\
PB4 & 576 & 4.8176 & 0.9673 & 0.9723 & $5.13\times10^{-3}$ & $1.49\times10^{-3}$ & $1.47\times10^{-3}$ \\
PB4 & 1024 & 3.0989 & 0.4224 & 0.4240 & $3.03\times10^{-3}$ & $5.97\times10^{-4}$ & $5.92\times10^{-4}$ \\
PB4 & 2304 & 0.4813 & 0.1185 & 0.1282 & $4.23\times10^{-4}$ & $1.17\times10^{-4}$ & $1.25\times10^{-4}$ \\
PB4 & 4096 & 0.2700 & 0.0704 & 0.0896 & $2.27\times10^{-4}$ & $6.05\times10^{-5}$ & $7.85\times10^{-5}$ \\
\bottomrule
\end{tabular}
\end{adjustbox}
\end{table}

\subsection{Reference overlap and spin-string support}

We normalize the independently converged full-CAS vector and each embedded variational vector before evaluating the overlap. For fixed string sets $U,V$ and the projector $P_{UV}$ onto their product,
\begin{equation}
 |\langle\Psi_{\rm CAS}|\Phi\rangle|^2
 \leq \|P_{UV}\Psi_{\rm CAS}\|^2
 =\sum_{a\in U,b\in V}|C_{ab}|^2
 \leq \min\left\{\sum_{a\in U}p_a,\sum_{b\in V}q_b\right\}.
\end{equation}
Maximizing each marginal sum separately gives the bound in the main text. The best rows and columns need not capture their separate optima jointly. The bound applies to occupation strings in the frozen orbitals and need not survive orbital rotations. It does not constrain a general expansion in $B^2$ determinants. For example, at $M=4096$ the union of spin strings appearing in the PB4 CIPSI list has size 411. Forming every pairing of that common pool would require 168921 determinants. The bound tests whether a different choice of only 64 strings per spin could achieve the same overlap.

\subsection{Crossing initialization with the update rule}

We repeated the two EN updates from each of the ten measured-label pools, each of the ten orbital-linked ideal pools and a single diagonal pool per schedule and system. The label pools use the fixed-particle-number counts and pooled marginal, with ascending integer tie breaking. The diagonal pool uses increasing $H_{(s,s),(s,s)}$. The initial product and all subsequent target dimensions are identical within each comparison. The hardware schedule starts at $B=4$ for PB2 and $B=8$ for PB3 and PB4. Ideal samples follow Section~\ref{sec:matched-validation}, starting at $B=4$. After the first solve, the individual update adds determinants directly and the product update adds spin strings. Both use the full parent set and unshifted Hamiltonian above. Table~\ref{tab:crossed} gives selected results. This separate calculation removes the parent cap and spin penalty used in the primary AS-SQD workflows. Its source effects are descriptive and are excluded from the planned tests in Section~\ref{sec:si-statistics}.

\begin{table}[htbp]
\centering
\caption{Mean ground-state errors in $\mha$ for the two EN updates. Each sampled entry averages ten runs. D denotes one diagonal initialization for the corresponding schedule. Hardware and ideal samples are analyzed separately.}
\label{tab:crossed}
\small
\begin{tabular}{llrrrrr}
\toprule
 & & & \multicolumn{2}{c}{Product} & \multicolumn{2}{c}{Individual} \\
\cmidrule(lr){4-5}\cmidrule(lr){6-7}
Model & Sample & $M$ & Sampled & D & Sampled & D \\
\midrule
PB2 & Hardware & 576 & 0.00352 & 0.00352 & $1.518\times10^{-5}$ & $1.485\times10^{-5}$ \\
PB2 & Ideal & 576 & 0.00352 & 0.00352 & $1.629\times10^{-5}$ & $1.609\times10^{-5}$ \\
PB3 & Hardware & 256 & 2.99856 & 2.74699 & 0.24985 & 0.25508 \\
PB3 & Hardware & 4096 & 0.04086 & 0.04086 & 0.00156 & 0.00156 \\
PB3 & Ideal & 256 & 2.65668 & 2.74699 & 0.21098 & 0.20883 \\
PB3 & Ideal & 4096 & 0.04086 & 0.04086 & 0.00156 & 0.00156 \\
PB4 & Hardware & 256 & 7.31215 & 7.58775 & 2.73951 & 2.72917 \\
PB4 & Hardware & 4096 & 0.27004 & 0.27004 & 0.07050 & 0.07050 \\
PB4 & Ideal & 256 & 6.79474 & 6.97343 & 2.41736 & 2.41366 \\
PB4 & Ideal & 4096 & 0.27004 & 0.27004 & 0.07049 & 0.07048 \\
\bottomrule
\end{tabular}
\end{table}

\subsection{Semistochastic perturbative check}

For the largest incomplete spaces we evaluated the SHCI second-order term with a two-replica estimator.\cite{Sharma2017SHCI,Li2018FastSHCI} Write $D_A=E-H_{AA}$ and $v_A=\sum_{I:\,|t_{AI}|\geq 10^{-6}\,\Eh}t_{AI}$. Each independent replica draws 4096 parents with replacement with probabilities $\pi_I=|c_I|/\sum_J|c_J|$. In the sampled sums $\hat u_A$ and $\hat v_A$, multiply each term by its multiplicity divided by $4096\pi_I$. For replicas 1 and 2 the estimator in Table~\ref{tab:shci-check} is
\begin{equation}
 \widehat E^{(2)}=\sum_{A\notin\mathcal S}
 \frac{v_A^2+\hat u_A^{(1)}\hat u_A^{(2)}-\hat v_A^{(1)}\hat v_A^{(2)}}{D_A}.
\end{equation}
Within a replica, both sums use the same draws. Independence between replicas gives the unscreened EN correction in expectation. We average 32 independent replica pairs and report the sample standard deviation divided by $\sqrt{32}$. For validation we also sum $u_A^2/D_A$ deterministically over the entire external space. All three estimates agree within 1.1 standard errors. These corrections use information outside the variational space and are excluded from the matched-dimension comparisons.

\begin{table}[htbp]
\centering
\caption{SHCI perturbative check in $\mha$. SE is the Monte Carlo standard error. The last column is the signed deviation of the semistochastically corrected energy from the full-CAS value.}
\label{tab:shci-check}
\small
\begin{adjustbox}{max width=\textwidth}
\begin{tabular}{lrrrrr}
\toprule
Model & $M$ & Semistochastic PT2 & SE & Exact PT2 sum & Signed error \\
\midrule
PB2 & 576 & $-3.36769\times10^{-4}$ & $9.24886\times10^{-7}$ & $-3.35766\times10^{-4}$ & $-1.04619\times10^{-5}$ \\
PB3 & 4096 & -0.0044497 & $6.38687\times10^{-6}$ & -0.0044450 & $5.58072\times10^{-5}$ \\
PB4 & 4096 & -0.0820494 & $2.07230\times10^{-5}$ & -0.0820327 & 0.0075386 \\
\bottomrule
\end{tabular}
\end{adjustbox}
\end{table}

\subsection{Population changes at fixed dimension}

Table~\ref{tab:ci-Pb} reports the total change on all Pb atoms relative to the doubly occupied reference. All three expansions use the same orbitals and start from that reference. For PB4, changing the EN update from product to individual selection reduces the absolute error in this population change from $1.31\times10^{-3}$ to $3.01\times10^{-4}$ electron. The population is a basis-dependent diagnostic. Unlike a variational energy, it can approach its full-CAS value from either side.

\begin{table}[htbp]
\centering
\caption{Correlation-induced increase in Pb Mulliken population (electrons) for the common-reference controls. The full-CAS column uses the complete active space for each model.}
\label{tab:ci-Pb}
\small
\begin{tabular}{lrrrrr}
\toprule
Model & $M$ & Product EN & CIPSI & HCI & Full CAS \\
\midrule
PB2 & 576  & 0.009856 & 0.009868 & 0.009870 & 0.009869 \\
PB3 & 4096 & 0.014634 & 0.014831 & 0.014770 & 0.014828 \\
PB4 & 4096 & 0.018920 & 0.019933 & 0.019357 & 0.020234 \\
\bottomrule
\end{tabular}
\end{table}
\subsection{Changing only the final selection in PB4}
\label{sec:si-update}

We repeated Section~\ref{sec:matched-validation} through the $48\times48$ product for each of the ten ideal samples and the diagonal control. Each calculation reproduced the corresponding 2304-determinant energy. We then either added 16 spin strings to form a $64\times64$ product or appended the 1792 external determinants with the largest EN scores. Both branches used the same parents and retained the entire initial product. We minimized the unshifted Hamiltonian in both final spaces. This differs from evaluating it in the spin-penalized state of Section~\ref{sec:matched-validation}, which gives $0.30015\,\mha$ for the product. All final $\langle S^2\rangle$ values were below $0.0007$.

The product gave $0.27004\,\mha$ error and recovered 93.50\% of the full-CAS Pb population change in every run. Individual selection gave $0.07479$--$0.07622\,\mha$ and 98.17--98.23\% for the ideal samples, and $0.07479\,\mha$ and 98.23\% for the diagonal control. Direct contraction with the full Hamiltonian verified the projected energies to within $10^{-9}\,\Eh$.

We also changed only the last update in the all-parent, unshifted calculation of Section~S12.3. Both the measured and diagonal starts gave $0.07336\,\mha$ at 4096 determinants. We timed initialization, selection, and diagonalization in a common implementation, excluding integral and connectivity setup, quantum sampling, and PT2. Each of ten randomized blocks comprised three EN paths per source (product, final update only, and individual throughout) and the two common-reference controls. Each path ran in a fresh Linux process with one BLAS thread and a 2~GiB address-space limit. Median wall times for the three measured-input paths were 0.980, 0.993, and 1.001~s, respectively, compared with 1.045~s for CIPSI and 1.107~s for HCI. All 80 runs took less than 1.3~s and used less than 225~MiB of peak resident memory. These timings characterize this implementation only.

\subsection{Sensitivity to a terminal Pb--I distance in PB2}
\label{sec:si-stretch}

Among iodides with one Pb neighbor within 3.6~\AA, we chose the one with the largest total Mulliken contribution to the two occupied active orbitals. We moved it along the Pb--I bond to 1.00, 1.25, 1.50, and 2.00 times the initial distance of 2.970~\AA. At each geometry we symmetrically orthonormalized the frozen core in the new overlap metric, projected it out of the active orbitals, and symmetrically orthonormalized the latter. We rebuilt the density-fitted CAS(4,8) Hamiltonian without orbital relaxation. The reference weight fell from 0.992 to 0.860, but the second and third natural occupations remained above 1.990 and below 0.005, respectively. The scan therefore provides a sensitivity check within a predominantly closed-shell model.

We refitted one LUCJ layer to CCSD amplitudes at each distance and used ten independent ideal samples of 10\,000 shots. The four most frequent pooled spin strings or the four lowest diagonal-energy strings initialized the all-parent product update at $B=4,8,16,24$. At $B=4$, mean ideal and diagonal errors were 3.584 and $3.176\,\mha$ at 2.970~\AA{} and 8.919 and $14.538\,\mha$ at 5.940~\AA, respectively. At the longest distance the errors were 2.090 and $3.400\,\mha$ at $B=8$, where common-reference CIPSI gave $0.624\,\mha$. Both product paths reached $0.205\,\mha$ at $B=16$. The early sensitivity to the source thus depended on geometry and diminished with expansion.
\FloatBarrier

\end{document}